\documentclass[reprint, superscriptaddress, aps, pra]{revtex4-2}
\usepackage{graphicx}
\usepackage{bm}
\usepackage{amsmath, amssymb, amsthm}
\usepackage{hyperref}
\usepackage{enumitem}
\usepackage{booktabs}
\usepackage{algorithm,algpseudocode}
\usepackage{xcolor}

\newtheorem{proposition}{Proposition}

\DeclareMathOperator{\Var}{Var}

\DeclareMathOperator{\Cov}{Cov}
\DeclareMathOperator{\Real}{Re}
\DeclareMathOperator{\Imag}{Im}
\DeclareMathOperator{\Tr}{Tr}
\DeclareMathOperator*{\argmin}{arg\,min}
\DeclareMathOperator*{\argmax}{arg\,max}

\def\DelayOp{\mathrm{D}}

\def\ah{\hat{a}}
\def\xh{\hat{x}}
\def\plusc{+\text{const}}
\def\ph{\hat{p}}

\def\eqdef{\overset{\mathrm{def}}{=}}
\def\Vm{\mathbf{V}}
\def\Vin{\mathbf{V}_{\mathrm{in}}}
\def\nullh{\hat{\delta}}
\def\Om{\bm{\Omega}}
\def\rv{\hat{\mathbf{r}}}
\def\uv{\mathbf{u}}
\def\xvh{\hat{\mathbf{x}}}
\def\xv{\mathbf{x}}
\def\yv{\mathbf{y}}

\def\Ob{\mathbf{O}}
\def\Um{\mathbf{U}}
\def\Hm{\mathbf{H}}
\def\Pm{\mathbf{P}}
\def\Xm{\mathbf{X}}
\def\Ym{\mathbf{Y}}

\newcommand{\Id}{\mathbf I}

\newcommand{\Tbar}{\overline{\mathbf T}}
\newcommand{\Vt}{\widetilde{\Vm}}

\newcommand{\Normal}{\mathcal N}

\newcommand{\DKL}{D_{\mathrm{KL}}}

\newcommand{\DST}{D_{\mathrm{S}}}

\begin{document}

\title{Photonic cluster states across time and frequency}

\author{Émilie Gillet}
\thanks{These two authors contributed equally.}
\affiliation{Laboratoire Kastler Brossel, Sorbonne Universit\'e, ENS-Universit\'e PSL, CNRS, Coll\`ege de France, 4 place Jussieu, 75252 Paris, France}

\author{Bastien Oriot}
\thanks{These two authors contributed equally.}
\affiliation{Laboratoire Kastler Brossel, Sorbonne Universit\'e, ENS-Universit\'e PSL, CNRS, Coll\`ege de France, 4 place Jussieu, 75252 Paris, France}

\author{Ra\'ul Leonardo Rinc\'on Celis}
\affiliation{Laboratoire Kastler Brossel, Sorbonne Universit\'e, ENS-Universit\'e PSL, CNRS, Coll\`ege de France, 4 place Jussieu, 75252 Paris, France}

\author{Valentina Parigi}
\email{valentina.parigi@lkb.upmc.fr}
\affiliation{Laboratoire Kastler Brossel, Sorbonne Universit\'e, ENS-Universit\'e PSL, CNRS, Coll\`ege de France, 4 place Jussieu, 75252 Paris, France}

\date{\today}

\begin{abstract}

Multiplexing across the degrees of freedom of light provides a powerful route towards scalable photonic quantum technologies. Beyond increasing the number of accessible quantum modes, combining different degrees of freedom can provide complementary functionalities for quantum computing and quantum machine learning. While experimental implementations have so far predominantly relied on either temporal or spectral multiplexing, their combination enables the generation of large-scale cluster states for measurement-based quantum computing and naturally accommodates the multidimensional input encoding and temporal memory required by quantum reservoir computing. Here, we report the first experimental generation of a time-frequency multiplexed continuous-variable cluster state by entangling successive pulses from a spectrally multimode squeezed-light source at telecommunication wavelengths operating at a repetition rate of 100 MHz. We observe squeezed nullifiers in six independently addressable spectral supermodes and perform quantum state tomography jointly across 30 time-frequency modes using a physically constrained expectation-maximization algorithm. We derive a protocol for quantum state teleportation across frequency modes and time bins, and demonstrate through numerical simulations based on the experimentally characterized resource how intrinsic optical memory can be exploited for nonlinear time series forecasting without electronic feedback. Our results establish time-frequency multiplexing as a versatile architecture for photonic quantum computing and quantum machine learning.

\end{abstract}

\maketitle

Photonics is one of the most promising platforms for quantum technologies, with applications ranging from computing and simulation to communications \cite{OBrien2009PhotonicTech}. The continuous-variable (CV) approach \cite{Braunstein2005CVReview} is particularly attractive: entangled or squeezed states can be generated deterministically, and are efficiently measured by homodyne detection, all at room temperature and high clock rates, leveraging components from existing telecommunication technologies. CV systems encode information in the quadrature operators of optical modes (qumodes), each of which is described by an infinite-dimensional Hilbert space. Most CV protocols rely on a resource state in which a large number of qumodes are entangled. Multiplexing across the available degrees of freedom of light enables the number of qumodes to be scaled up without an increase in the number of beam sources.

In \emph{time-multiplexed} systems, an optical parametric oscillator (OPO) or amplifier (OPA) is pumped by a continuous-wave laser to produce squeezed states that are interfered on a network of beam-splitters separated by delay lines, generating a continuous stream of entangled qumodes, each occupying a distinct time bin of a small number of beams. Initial experimental demonstrations \cite{Yokoyama2013FurusawaLargeCluster, Asavanant2019Cluster2D, Larsen2019LargeClusterState} have been followed by proofs of concept and roadmaps towards full-scale computers \cite{Yokoyama2026FullStackComputer, Aghaee2025XanaduArch, Madsen2022XanaduAdvantage, Yu2026Clavina}. By contrast, \emph{frequency-multiplexed} systems manipulate states whose entangled nodes are distinct optical frequency modes of the same beam \cite{Pfister2020Comb}. The time dimension is not exploited: consecutive pulses provide independent, identical copies of the same state. Such systems have been experimentally implemented with frequency combs \cite{Chen2014Microcombs, Yang2021Microcomb, Wang2025Microcombs, Jia2025}, in particular those produced by micro-resonators, or by pumping an OPO or waveguide with femtosecond laser pulses \cite{Araujo2014SPOPO, Cai2017Reconfigurable, Roh2025KSPOPO, Kouadou2023MUSIQS, RomanRodriguez2024Telecom}. In this regime, single-pass waveguides are particularly attractive as they can produce independent squeezed pulses at a rate exceeding \(100\,\mathrm{MHz}\), with pulse-by-pulse quadrature measurements made possible by high-bandwidth detectors \cite{Kouadou2026Homodyne, oriot2026optimalmultispectralsqueezingdeterministic, Altilia2026SimpleRobustHomodyne}. While both multiplexing approaches have been demonstrated separately, architectures that entangle qumodes across time and frequency have been proposed \cite{Alexander2016TimeFrequency, Wu2020Multidimensional, Du2023TimeFrequency} but have not yet been demonstrated experimentally.

The main motivation for such large entangled resources is universal quantum computing, in the continuous-variable measurement-based quantum computing (CV-MBQC) framework \cite{Raussendorf2002OneWay}, which recasts the computation as a sequence of adaptive measurements  on a large network of qumodes entangled according to a specific graph structure, known as a cluster state \cite{Menicucci2006Cluster, Gu2009Cluster}. In order to be truly universal, such systems must nonetheless either include ancillary non-Gaussian states, or perform non-Gaussian gates or measurements \cite{LloydBraunstein1999CV, Menicucci2006Cluster}, which enable the encoding of a qubit in a two-dimensional logical subspace of the infinite-dimensional Hilbert space of a bosonic mode, for example with the Gottesman-Kitaev-Preskill (GKP) code \cite{Gottesman2001GKP}.

Fault-tolerant operation of such devices remains a long-term goal, which motivates the search for applications feasible with noisy intermediate-scale quantum (NISQ) devices. Quantum reservoir computing (QRC)~\cite{Fujii2017Reservoir, Mujal2021Opportunities} is a promising candidate. Time series data is processed with a physical dynamical system, the reservoir, followed by a single trained linear layer~\cite{Lukosevicius2009Reservoir,Nakajima2021Reservoir} which maps measurements to the desired output. Quantum platforms are well suited for this task, as they can tap into a high-dimensional Hilbert space, and because dissipation, rather than being detrimental, can supply the fading memory that reservoir computing relies on~\cite{Sannia2024Dissipation}. Gaussian continuous-variable optical systems suffice for universal reservoir computing~\cite{Nokkala2021Gaussian}, and several schemes have been proposed based on this result~\cite{GarciaBeni2023ScalableReservoir, GarciaBeni2024Squeezing, Mujal2023Measurements, GarciaBeni2025TeleportationReservoir}. In particular, the experimental demonstration of Paparelle et al.~\cite{Paparelle2025Reservoir} encodes the input in the spectrum of the pump of a parametric down-conversion process and reads the resulting multimode squeezed states by homodyne detection, but its temporal memory needs to be externally provided by electronic feedback. This motivates us to propose a time- and frequency-multiplexed system that uses the temporal degree of freedom for memory, and the spectral one for input encoding, enabling direct measurement of the reservoir observables without closed-loop classical processing.

\section{Results} 

\begin{figure*}
    \centering
    \includegraphics[width=\textwidth]{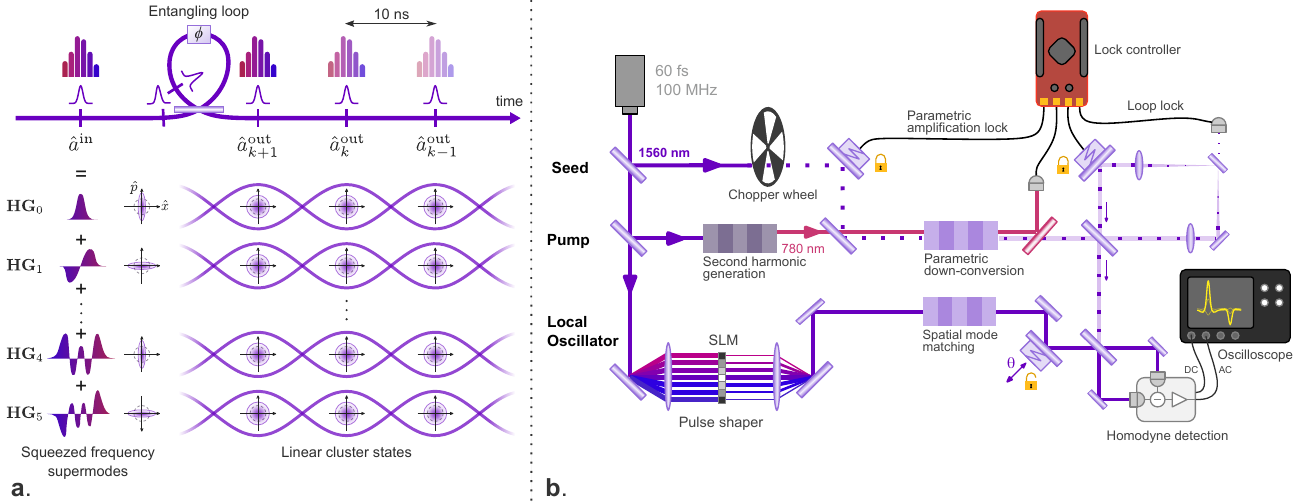}
    \caption{
a. \textbf{Time-frequency cluster state generation scheme}. The entangling loop generates parallel linear cluster states, one in each squeezed frequency supermode of the input state.
b. \textbf{Experimental setup}. The multimode entangled state produced by SPDC enters the loop. Mode-selective homodyne measurements alternate with periods of active phase locking, in sync with the chopper wheel.}
    \label{fig:scheme}
\end{figure*}

\subsection{Time-frequency cluster state generation}
Our approach to generating time-frequency multiplexed cluster states combines a spectrally multimode squeezed-light source with an optical entangling loop. The source generates quantum correlations between optical frequencies within each pulse, while the loop establishes quantum correlations between successive pulses. Crucially, the same optical loop operates simultaneously on all spectral supermodes, generating parallel temporal cluster-state structures, as illustrated in Fig. \ref{fig:scheme}.

\subsubsection{Multi-spectral entangled state}

Within a pulse, the correlations between the different optical frequencies are created via spontaneous parametric down-conversion (SPDC) in a single-pass waveguide. Photons of the pump will down-convert into pairs of photons at telecom wavelengths, creating correlations between the different frequencies. The generated light exhibits a rich modal structure, which originates from the nonlinearity of the waveguide and the spectral width of the pump. It can be decomposed into a basis of mutually uncorrelated squeezed spectral modes, called supermodes~\cite{Kouadou2023MUSIQS}. In our system, these supermodes are well approximated by the Hermite-Gauss spectral modes $\mathbf{HG}_n$~\cite{Patera2010SPOPO}. Alternatively, we can describe the state in a basis of narrow frequency bands, the so-called \emph{frexel} basis. Our system being single-pass, each pulse is independent and shows no correlation with those in the preceding and following time bins. Modes are thus conveniently described by their operators $\hat{a}_{k,\mathbf{f}}$ where $\mathbf{f}$ refers to a frexel or Hermite-Gauss mode, and $k$ is the index of a time bin.

\subsubsection{Entangling pulses in an optical loop}
\label{sec:loop_theory}

Optical loops employing a beam-splitter and a delay line have been introduced in \cite{Menicucci2010Loop,Takeda2017LoopTheory} and experimentally demonstrated in \cite{Takeda2019Loop} to produce a linear cluster state from a single source that deterministically generates a train of squeezed pulses. In this work, we implement the same scheme as in \cite{Takeda2019Loop} to add temporal correlations to the frequency correlations already existing in our spectrally multimode source.

The scheme of the loop is given in panels a) and b) of Fig.~\ref{fig:scheme}. A train of independent squeezed states is sent onto a beam-splitter characterized by its reflectivity and transmittance in amplitude $r$ and $t$. Part of the pulse is reflected outside the loop while the other part enters the loop. The length of the loop is chosen according to the repetition rate of the laser such that the transmitted pulse will acquire a $\pi/2$ phase shift and interfere with the next incoming pulse as in a cavity. This transformation is a change of basis from the incoming modes associated with the operators $\hat{a}^\mathrm{in}_{k,\mathbf{f}}$ to the output mode operators $\hat{a}^\mathrm{out}_{k,\mathbf{f}}$. Since the loop solely comprises linear optical elements, it affects all the frequency modes in the same way and the mode $\mathbf{f}$ can thus be an arbitrary frequency mode. Moreover, in the absence of temporal modulations, the loop transformation is invariant under temporal translations by one pulse period. The transformation of the loop is described by the two equations:
\begin{equation}
    \hat{a}_{k,\mathbf{f}}^\mathrm{loop} = t \hat{a}_{k,\mathbf{f}}^\mathrm{in} + ir\hat{a}_{k - 1, \mathbf{f}}^\mathrm{loop}, \qquad
    \hat{a}_{k,\mathbf{f}}^\mathrm{out} = -r \hat{a}_{k,\mathbf{f}}^\mathrm{in} +it\hat{a}_{k - 1, \mathbf{f}}^\mathrm{loop}.
\end{equation}
The entanglement structure of a continuous-variable cluster state is described by a set of operators, known as nullifiers, which are linear combinations of the quadrature operators. For our scheme, solving the above equations yields the following nullifiers:
\begin{equation}
    \hat{\delta}_{k,\mathbf{f}}  \overset{\mathrm{def}}{=} \frac{t^2}{r}\hat{p}^\mathrm{out}_{k,\mathbf{f}} - \left(\hat{x}^\mathrm{out}_{k-1,\mathbf{f}} + \hat{x}^\mathrm{out}_{k+1,\mathbf{f}}\right).
    \label{eqn:key_loop_equation}
\end{equation}
For a given frequency supermode of our system, for instance $\mathbf{HG_0}$, in the infinite input squeezing limit, the nullifiers of our state vanish: $\hat{\delta}_{k,\mathbf{HG_0}} = 0$. In particular, when the beam-splitter is such that $t^2 = r$, which is satisfied with $t^2 = \frac{\sqrt{5} - 1}{2}$ and considered in \cite{Takeda2019Loop}, a linear cluster, also known as a (single-)rail state or \emph{quantum wire}, is produced. For finite squeezing, the variance of the normalized nullifier matches the input squeezing variance. Derivations are provided in \autoref{sec:nullifier} of the Supplementary Material.

\subsection{Experimental characterization of the quantum resource}
To characterize the generated quantum resource, we perform covariance matrix tomography in two complementary spectral bases. In the Hermite-Gauss supermode basis, we investigate the temporal cluster-state structure and extract the corresponding nullifier variances. In the frequency-band basis, we reconstruct the correlations across both temporal and spectral modes, providing a description of the Gaussian state within the selected time-frequency window.

\subsubsection{Covariance matrix and noise spectrum}
\label{sec:autocorrelation_and_spectrum}

Since we produce a non-displaced Gaussian state, it is entirely characterized by its covariance matrix $\mathbf{\Gamma}_{i, \mathbf{f},j,\mathbf{g}} = \frac{1}{2}\langle \mathbf{r}_{i,\mathbf{f}} \mathbf{r}_{j,\mathbf{g}}^T + (\mathbf{r}_{j,\mathbf{g}}\mathbf{r}_{i,\mathbf{f}}^T)^T\rangle$, with $\mathbf{r}_{k, \mathbf{f}} = (\hat{x}_{k,\mathbf{f}}^\mathrm{out}, \hat{p}_{k,\mathbf{f}}^\mathrm{out})^T$, of zero mean. Time invariance implies that its elements only depend on the time lag $j-i$ between temporal bins, and we denote $\mathbf{\Gamma}_{\mathbf{f},\mathbf{g}}(k) = \mathbf{\Gamma}_{i, \mathbf{f},i+k,\mathbf{g}}, \forall i$. All the covariance matrices we consider thus have a block-Toeplitz structure. For example, restricting ourselves to a single frequency mode:

\begin{equation}
\Vm_{\mathbf{f}} = \begin{pmatrix} \mathbf \Gamma_\mathbf{f, f}(0) & \mathbf \Gamma_\mathbf{f, f}(1) & \mathbf \Gamma_\mathbf{f, f}(2) & \ldots  \\
\mathbf \Gamma_\mathbf{f, f}(1)^T & \mathbf \Gamma_\mathbf{f, f}(0) & \ddots & \ddots \\
\mathbf \Gamma_\mathbf{f, f}(2)^T & \mathbf \Gamma_\mathbf{f, f}(1)^T & \ddots & \ddots  \\
\vdots & \ddots & \ddots & \\
\end{pmatrix},
\label{eqn:single_mode_covmat}
\end{equation}

with each $\mathbf \Gamma_\mathbf{f, f}(k)$ a $2 \times 2$ matrix, the analytical derivation of which is given in \autoref{sec:analytical_covariance_matrix} of the Supplementary Material. As expected for linear cluster states, two-point quadrature correlations are predominantly local, even though the entangled network extends over a large number of temporal modes. The sequential generation of entanglement between successive time bins allows the cluster-state structure to be extended along the entire pulse train, as demonstrated in previous experiments on time-multiplexed cluster states \cite{Yokoyama2013FurusawaLargeCluster, Asavanant2019Cluster2D, Larsen2019LargeClusterState}. In our loop-based architecture, correlations decay with increasing temporal separation. Owing to the time invariance of our system, we can therefore characterize the local correlation structure of the extended network by estimating the covariance matrix within a finite-size neighborhood around an arbitrary pulse. At a quadrature angle $\theta$, over a sequence of consecutive pulses, the autocorrelation function $\gamma_{x_\theta, \mathbf{f}}(k)
=\left\langle \hat x_{\theta,n, \mathbf{f}}\hat x_{\theta,n+k,\mathbf{f}}\right\rangle$ also characterizes these correlations.

\begin{figure}
    \centering
    \includegraphics[width=\linewidth]{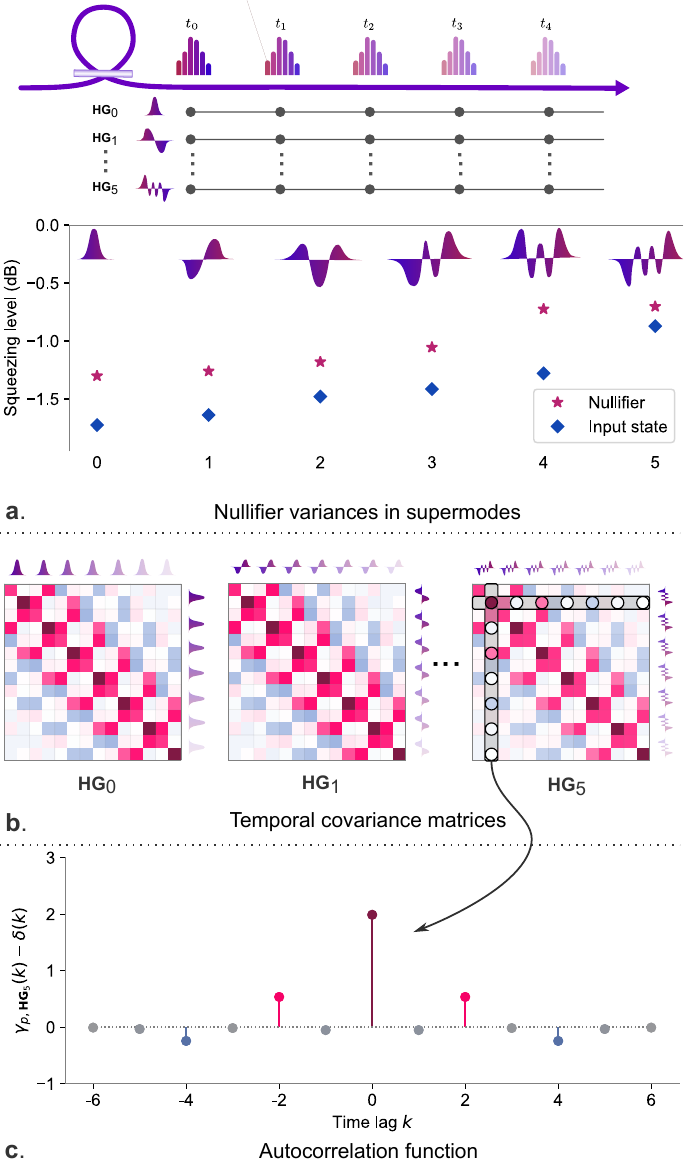}
    \caption{
a. \textbf{Measured nullifiers} of the single-rail cluster state in each of the six Hermite-Gauss supermodes.
b. \textbf{Covariance matrix tomography.} For improved contrast, the identity is subtracted from the diagonal of the covariance matrix. 
c. \textbf{Autocorrelation function} of quadrature measurements, which reveals temporal correlations between time bins.
}
    \label{fig:hg_covariance}
\end{figure}

Equivalently, the quadrature noise spectrum can be measured directly using an electronic spectrum analyzer. When adjacent pulses are not correlated, the spectrum is flat in the detector passband, all electronic frequencies reaching their squeezing or anti-squeezing extrema at the same value of $\theta$. The entangling loop acts as an all-pass filter, introducing a frequency-dependent rotation of the squeezing angle. Consequently, at a given homodyne phase, squeezing and anti-squeezing can be observed simultaneously at different electronic frequencies.

\subsubsection{Tomography and cluster-state nullifiers}
\label{sec:experimental_tomography}

Rather than directly measuring the variance of the nullifiers of \eqref{eqn:key_loop_equation}, we perform a tomographic reconstruction of the state in different bases, allowing post hoc computation of nullifier variances, but also providing a digital twin of our source for simulating protocols.

\paragraph{Single-rail cluster states in the supermode basis} 

The tomography procedure is repeated for each of the first six Hermite-Gauss modes, which approximate the supermodes of our system, in order to reconstruct the matrices $\mathbf{V}_{\mathbf{HG}_n}$ of \eqref{eqn:single_mode_covmat}. 
Since these frequency modes are squeezed, each mode is expected to host a single-rail cluster state characterized by the nullifier defined in \eqref{eqn:key_loop_equation}. The corresponding measured nullifiers are plotted in Fig.~\ref{fig:hg_covariance} and all lie below shot-noise level, with a squeezing level close to the input squeezing and reaching up to approximately $1.3$~dB. The remaining difference between the measured nullifiers and the input squeezing can be explained by the optical losses inside the loop and imperfect mode-matching at the beam-splitter. The structure of the reconstructed  covariance matrices agrees with the theoretical predictions, and parameters such as input squeezing and anti-squeezing levels, loop loss and loop phase can be fitted from the matrices, in good agreement with known experimental conditions (see \autoref{sec:fit} of the Supplementary Material). 

The loop also produces longer-range correlations that are absent from an ideal cluster state constructed using $C_Z$ gates. This difference in structure might be surprising and is noted in \cite{Gu2009Cluster}: there exists a class of states, the cluster-type states, which share the same nullifiers as the canonical cluster state while having a different covariance matrix, even in the infinite squeezing limit.

\begin{figure}
    \centering
    \includegraphics[width=\linewidth]{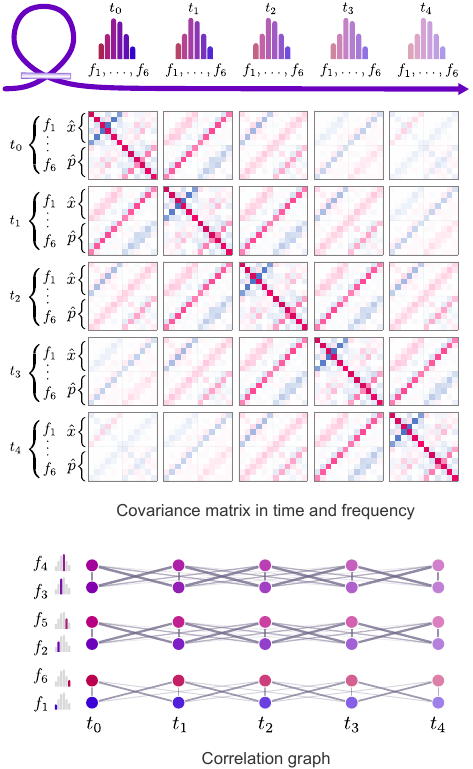}
    \caption{\textbf{Tomography in the time-frequency basis}. For improved contrast, the identity is subtracted from the diagonal of the covariance matrix. The strength of correlations across time bins and frexels can be summarized as a graph, showing that the strongest correlations are between a frexel and its symmetric twin in the next time-step.}
    \label{fig:tf_covariance}
\end{figure}

\paragraph{Time-frequency tomography}

We then characterize our state in a time-frequency basis. Each element of this basis corresponds to one of $N=6$ frexels in one of $W=5$ adjacent time bins, leading to $30$ time-frequency modes and a $60 \times 60$ covariance matrix. The covariance matrix reconstructed by maximum-likelihood tomography is presented in Fig.~\ref{fig:tf_covariance}. This matrix can also be visualized in the form of a graph (depicted below the matrix in the figure) representing the strength of the correlations between different times and frequencies. This graph shows that between two adjacent time bins, a frexel is strongly correlated with its symmetric twin. Thus, the time-correlation structure naturally consists of three distinct blocks, each corresponding to a pair of frexels. A least-squares fit of the loop parameters and multi-spectral input state (see Supplementary Material) provides all the quantities needed for the numerical simulation of Gaussian protocols employing our resource state.

\subsection{Teleportation across time and frequency}
\label{sec:teleportation}

\begin{figure*}[ht]
    \centering
    \includegraphics[width=\textwidth]{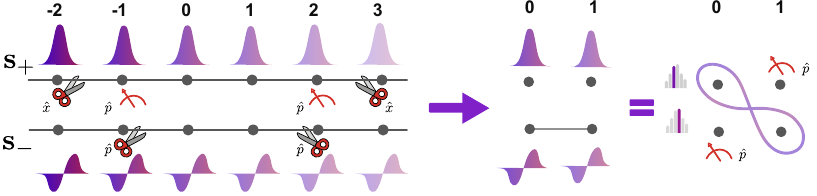}
    \caption{\textbf{Time-frequency teleportation}. A sequence of joint homodyne measurements of a pair of frexels can harness the underlying single-rail cluster states existing in both their sum $\mathbf{s}_+$ and difference $\mathbf{s}_-$ modes for teleportation.}
    \label{fig:teleportation_protocol}
\end{figure*}

The simplest measurement-based quantum computing (MBQC) protocol \cite{Gu2009Cluster}, directly leveraging the single-rail cluster resource available in each $\mathrm{HG}$ mode, is to teleport a quantum state encoded in one of these modes to a later time bin. However, our resource state also enables gates involving both temporal and spectral modes. By exploiting the correlations between time bins and frequency modes shown in Fig.~\ref{fig:tf_covariance}, a suitable sequence of measurements and feedforward corrections establishes a deterministic relationship between the quadratures of mode $\mathbf{f}_1$ at $k=0$ and its symmetric counterpart $\mathbf{f}_2$ at $k=1$, providing a resource for quantum teleportation \cite{Pirandola_2006}. For simplicity, the following analysis assumes infinite input squeezing and $t^2 = r$. The protocol is illustrated in Fig.~\ref{fig:teleportation_protocol}.

The frequency modes $\mathbf{s}_{\pm}=(\mathbf{f}_1\pm\mathbf{f}_2)/\sqrt{2}$ are independent and squeezed in orthogonal quadratures. After propagation through the loop, and in the infinite squeezing limit, the following holds:
$$
\left\{
\begin{aligned}
\hat{p}_{k,\mathbf{s}_{+}}
&=
\hat{x}_{k-1,\mathbf{s}_{+}}
+
\hat{x}_{k+1,\mathbf{s}_{+}},\\
-\hat{x}_{k,\mathbf{s}_{-}}
&=
\hat{p}_{k-1,\mathbf{s}_{-}}
+
\hat{p}_{k+1,\mathbf{s}_{-}}.
\end{aligned}
\right.
$$
Note that the nullifiers on the $\mathbf{s}_{-}$ rail are rotated by $\pi/2$ relative to those on the $\mathbf{s}_{+}$ rail. The protocol then consists of two steps.

\paragraph{Step 1.} We measure $\hat{p}$ in both modes $\mathbf{s}_{+}$ and $\mathbf{s}_{-}$ at time bins $k=-1$ and $k=2$. We also measure $\hat{x}$ in mode $\mathbf{s}_{+}$ at $k=-2$ and $k=3$. On the $\mathbf{s}_{+}$ rail, these measurements leave two independent $\hat{x}$-squeezed states in modes $(0,\mathbf{s}_{+})$ and $(1,\mathbf{s}_{+})$. On the $\mathbf{s}_{-}$ rail, they leave a two-node cluster state connecting $(0,\mathbf{s}_{-})$ and $(1,\mathbf{s}_{-})$.\\
The detailed calculations can be found in \autoref{sec:teleportation_derivation} of the Supplementary Material.

\paragraph{Step 2.} We then measure $\hat{p}_{0,\mathbf{f}_2}$ and $\hat{p}_{1,\mathbf{f}_1}$ and  apply the corresponding displacements. This leads to the following relations in the $\{ \mathbf{f}_1,\mathbf{f}_2\}$ basis:
$$
\left\{
\begin{aligned}
\hat{p}_{0,\mathbf{f}_1}
&= 2\hat{x}_{1,\mathbf{f}_2},\\
\hat{x}_{0,\mathbf{f}_1}
&= \frac{1}{2}\hat{p}_{1,\mathbf{f}_2}.
\end{aligned}
\right.
$$

A joint Bell measurement on an arbitrary input state and mode $(0,\mathbf{f}_1)$, followed by the appropriate displacement corrections, therefore teleports the input state to mode $(1,\mathbf{f}_2)$. In the ideal limit, the input state is transformed by a $\pi/2$ rotation followed by $6\,\mathrm{dB}$ of squeezing along the $\hat{x}$ quadrature.

The required simultaneous quadrature measurements on modes $\mathbf{s}_{+}$ and $\mathbf{s}_{-}$ can be performed with multi-pixel homodyne detection \cite{Ferrini2013Multipixel,2021CaiQuantumEnhanced}. Measuring the same quadrature in $\mathbf{f}_1$ and $\mathbf{f}_2$ allows the corresponding quadratures of $\mathbf{s}_{+}$ and $\mathbf{s}_{-}$ to be reconstructed by digitally combining the measurement outcomes. This configuration does not, however, provide simultaneous access to $\hat{x}_{\mathbf{s}_{-}}$ and $\hat{p}_{\mathbf{s}_{+}}$.

\subsection{Reservoir computing with optical memory}

Time-frequency multiplexing provides two complementary functionalities for reservoir computing: spectral modes enable the encoding of multidimensional inputs, while temporal correlations provide an intrinsic optical memory. We propose exploiting these functionalities by encoding successive inputs in frequency-selective phase shifts within the optical loop and reading out the resulting dynamics through multi-pixel homodyne detection. In contrast to the scheme demonstrated in \cite{Paparelle2025Reservoir}, temporal memory is directly provided by the optical loop, without the need for electronic feedback, closer to the original architecture of \cite{GarciaBeni2023ScalableReservoir}.

\paragraph{Input encoding and reservoir dynamics} A reservoir computing scheme is defined by how the input time series $\mathbf{s}_k$ is mapped to the controllable parameters of our system, and which quantities $\mathbf{O}_k$ are read out. Here the input is encoded in the per-frexel phase imprinted by the loop: at time step $k$ the beam circulating in the loop receives in frexel $m$ a phase shift

\begin{equation}
\phi_{k,m} = \phi + \pi \alpha_m s_{k,m}.
\label{eq:encoding}
\end{equation}

As in \cite{Paparelle2025Reservoir}, the scaling factors $\alpha_m$ are drawn at random and kept fixed. With $\Um_k = \operatorname{diag}(e^{i \phi_{k,1}}, \dots, e^{i \phi_{k,N}})$ and $\eta$ the loop efficiency, the loop recurrence is:
\begin{equation}
\hat{\mathbf{a}}^{\mathrm{loop}}_k = t \hat{\mathbf{a}}^{\mathrm{in}}_k
+ r \sqrt{\eta} \Um_k \hat{\mathbf{a}}^{\mathrm{loop}}_{k-1}, \qquad
\hat{\mathbf{a}}^{\mathrm{out}}_k = -r \hat{\mathbf{a}}^{\mathrm{in}}_k
+ t \sqrt{\eta} \Um_k \hat{\mathbf{a}}^{\mathrm{loop}}_{k-1},
\label{eqn:reservoir_loop}
\end{equation}
with added vacuum noise of amplitude $\sqrt{1 - \eta}$ in both modes. Multi-pixel homodyne detection measures one quadrature per frexel and per pulse, $\hat{x}_{k,m} = \hat{x}^{\mathrm{out}}_{k,m} \cos \theta_m + \hat{p}^{\mathrm{out}}_{k,m} \sin \theta_m$, at fixed, randomly initialized angles $(\theta_m)$. The input sequence is sent $K$ times and the observables are elements of the unconditional covariances:

\begin{equation}
\mathbf{\Gamma}_k(l) = \Cov\left(\hat{\mathbf{x}}_{k}, \hat{\mathbf{x}}_{k-l}\right),
\qquad 0 \leq l < L.
\label{eq:observables}
\end{equation}

We keep the $N(N+1)/2$ distinct elements of $\mathbf{\Gamma}_k(0)$ and, for $l \geq 1$, the $N$ elements $[\mathbf{\Gamma}_k(l)]_{m,N-m-1}$. These $\dim \Ob_k = N(N+1)/2 + N(L-1)$ values form the vector $\Ob_k$ fed to the output layer, and the final output is $\tilde{\mathbf{y}}_k = \mathbf{W} \Ob_k + \mathbf{b}$, with $\mathbf{W}$ trained by linear or logistic regression.

\begin{figure*}
\centering
\includegraphics[width=\textwidth]{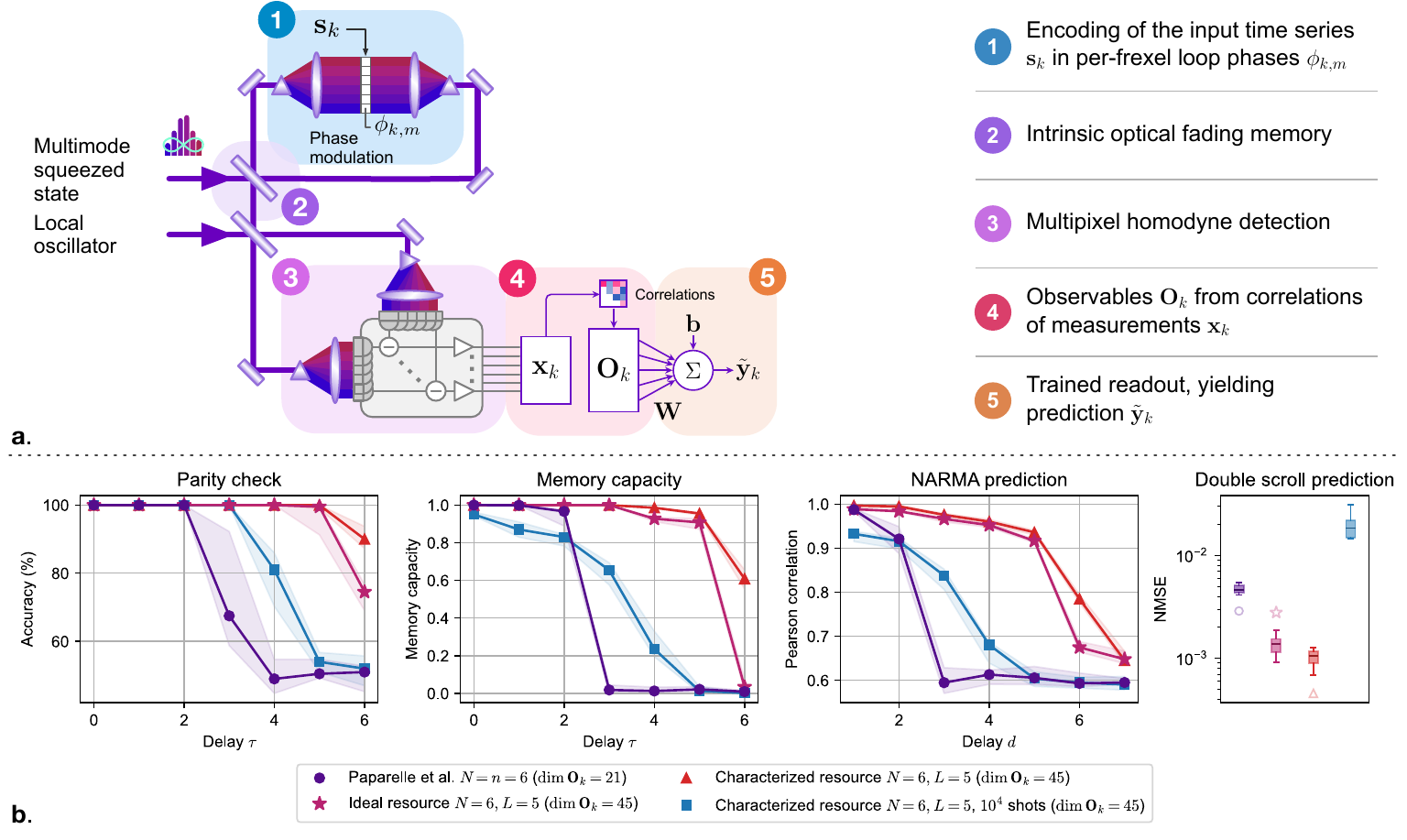}
\caption{
a. \textbf{Reservoir computing scheme}. A multidimensional time series is encoded with a time-varying, frequency-selective phase shift in the loop. Correlations between the measurements of multi-pixel homodyne detection provide diverse nonlinear transformations of the input with fading memory.
b. \textbf{Benchmark results}. For each time series learning or prediction task, the median over 10 trials of the task-specific figure of merit is shown with interquartile ranges as shaded areas. $\dim \Ob_k$ is the number of observables fed to the trained layer. The parity and memory tasks are solved for $\tau \leq L$, with the characterized resource outperforming the ideal one. Finite-sample effects degrade accuracy for most tasks.}
\label{fig:reservoir_results}
\end{figure*}

\paragraph{Nonlinear memory} After $l$ round trips in the loop, each frexel of the circulating pulse acquires a total phase

\begin{align}
\Phi_{k, l, m} = l \phi + \pi \alpha_m \sum_{j=0}^{l-1} s_{k - j, m}.
\end{align}

The optical field therefore retains information about previous inputs, while the measured covariance elements depend nonlinearly on the accumulated phase, so the loop provides both memory and nonlinear processing without electronic feedback. The contribution of earlier inputs progressively decreases as a result of the beam-splitter coupling and optical losses, naturally providing the fading memory required for reservoir computing.

This protocol requires two elements absent from our current setup, but experimentally feasible: multi-pixel homodyne detection, and phase modulation in frequency-demultiplexed channels (for example with an electro-optic modulator). Classical post-processing consists in the multiplication and accumulation of $\dim \Ob_k$ measurements per input sample and repetition, to build the empirical covariance matrices.

\paragraph{Numerical benchmarking}
To assess the performance of the proposed reservoir architecture, we simulate its dynamics using a digital twin of our experimentally characterized resource, parameterized by the input covariance matrix, loop phase and optical losses extracted from time-frequency tomography. We compare its performance with that of an idealized lossless resource with $3$~dB of input squeezing and with the reservoir architecture previously demonstrated in \cite{Paparelle2025Reservoir}. We additionally investigate the impact of finite measurement statistics on the performance of the proposed protocol.

Three tasks from~\cite{Paparelle2025Reservoir} are chosen for evaluation. The parity check task learns $y^{(\tau)}_k = \bigoplus_{m=0}^{\tau} x_{k-m}$ and is evaluated by the accuracy; the memory task learns $y^{(\tau)}_k = x_{k-\tau}$ and is evaluated by the squared correlation coefficient; the double-scroll task predicts the next state of a chaotic system and is evaluated by the normalized mean-squared error (NMSE). We also consider the NARMA-$d$ prediction task, evaluated by the Pearson correlation coefficient as in~\cite{Henaff2024OpticalPhaseEncoding}. The baseline is the \emph{General encoding} scheme of~\cite{Paparelle2025Reservoir} with the same number of encoding $N$ and readout $n$ frexels as our proposal, $N = n = 6$ and $\dim \Ob_k = 21$ (raising its readout to 45 observables brought no appreciable gain). \autoref{fig:reservoir_results} reports simulation results with $N = 6$ and $L = 5$ ($\dim \Ob_k = 45$), for the ideal resource and for the one produced by our setup. In the latter case, an additional simulation accounts for finite-sample effects by estimating observables from $K = 10^4$ simulated repetitions rather than by direct computation of the covariance matrix. The baseline, whose electronic feedback reinjects estimation errors at every step, breaks down under the same finite statistics.

The proposed architecture substantially improves the temporal processing capabilities of the reservoir compared with the baseline. The parity check task is solved for delays up to \(\tau=L\), while the baseline already fails for \(\tau>2\). The memory capacity remains above 0.99 up to \(\tau=3\), compared with 0.02 for the baseline at the same delay. For chaotic time series forecasting, the experimentally characterized resource reduces the prediction error by more than a factor of four, with an NMSE of \(1.1\times10^{-3}\) compared with \(4.7\times10^{-3}\) for the baseline.
Finite statistics affect the tasks unequally: while the parity results are unaffected for $\tau \leq 3$, the memory capacity is reduced to 0.65 at $\tau=3$ and the double-scroll and NARMA prediction accuracy is severely degraded. Beyond one-step-ahead prediction, we investigate the ability of the proposed reservoir to reproduce chaotic dynamics in autonomous operation, where each prediction is fed back as the next input. In the limit of infinite measurement statistics, simulations based on the experimentally characterized resource reproduce the characteristic two-lobed structure of the Lorenz attractor in nine out of ten runs (Supplementary \autoref{sec:attractor}).

Surprisingly, the characterized resource performs better than the ideal one, despite its lower squeezing and its impurity. We attribute this to two effects. First, the loop loss damps the contribution of older pulses and acts as fading memory. Second, the ideal resource is highly symmetric, and thus several observables respond to the input in the same way and are redundant for the output layer, while the measured covariance exhibits many small residual correlations which make the readout more diverse. This is reflected in the kernel quality of the reservoir, which increases from 28 for the idealized resource to 45 for the experimentally characterized resource, reaching the full dimension of the observable vector (see Supplementary Material, \autoref{sec:reservoir}).

\section{Discussion}

In this experiment, we successfully demonstrated the generation of complex time-frequency Gaussian states of light. We characterized the generated state by performing a tomography of its covariance matrix in 30 time-frequency modes, using a novel and scalable tomography algorithm. In the cluster state framework, our state is described as an ensemble of parallel single-rail clusters, one in each of the Hermite-Gauss supermodes, the first six of them exhibiting a nullifier below the shot noise level. The architecture offers two complementary routes to scalability: increasing the number of spectrally squeezed supermodes and extending the cluster-state rails along the optical pulse train, with the same entangling loop operating simultaneously on all spectral modes. This state can be used as a resource for different quantum information protocols. In particular, even though the single-rail cluster states in the Hermite-Gauss basis are independent, the entanglement between distinct frequencies can be used to perform a teleportation gate across frequency and time bins.

Encoding a multi-dimensional input vector in the per-frexel phase shift imprinted by the loop, and exploiting the memory provided by temporal correlations, make our system a suitable platform for time series processing in the QRC paradigm. A noteworthy advantage of this protocol compared to Paparelle et al.~\cite{Paparelle2025Reservoir} is that the input sequence is applied at the repetition rate of the laser, without any electronic feedback, and with a simple post-processing procedure consisting in accumulating products of observed samples. The memory range is a physically tunable parameter, set by the loss and beam-splitter transmittance of the loop. Interestingly, numerical benchmarks based on the experimentally characterized resource indicate that deviations from an ideal cluster state can be beneficial for reservoir computing. Optical losses naturally contribute to fading memory, while residual correlations can enrich the diversity of the reservoir observables by breaking the symmetries of the ideal state. This highlights the different requirements placed on photonic quantum resources by measurement-based quantum computing and quantum machine learning, and suggests that the properties of time-frequency multiplexed states can be engineered according to the targeted computational paradigm.

Implementing these protocols requires multi-pixel homodyne detection with pulse-by-pulse temporal resolution. Simultaneous homodyne detection of several frequency bands \cite{2021CaiQuantumEnhanced,Ra2026Camera,Li2026Multipixel} and pulse-resolved detection at our repetition rate \cite{Kouadou2026Homodyne, Altilia2026SimpleRobustHomodyne} have each been demonstrated, and combining them for the few channels needed here is a realistic next step. A thorough characterization of the most squeezed frequency modes of our source, along with its spatial modal structure, is necessary to reach the squeezing levels required for robust CV-MBQC applications. A higher input squeezing level, more multi-pixel homodyne channels, and greater SLM optical complexity would also give access to a larger number of simultaneous frequency modes.

This experimental demonstration has only focused on the production of a Gaussian resource, and all protocols presented here can be efficiently simulated by a classical computer. Introducing a non-Gaussian source or gate into our system is thus a necessary step towards universal quantum computation capabilities. Engineering of non-Gaussian resources in a programmable frequency mode has already been demonstrated \cite{Ra2020SPOPO}, and the potential for integration of these techniques \cite{Namdar2025Waveguide} makes them a natural match for our time- and frequency-multiplexed platform. As demonstrated by the reservoir computing protocol, generalizations of our scheme involving time-dependent and frequency-selective transformations in the loop could help produce structures other than a single-rail cluster, tailored to specific CV-MBQC architectures. The deterministic operation, mode addressability and compatibility of our scheme with telecommunication technologies also make it a promising platform for quantum communications and networking.

\section{Methods}
\subsection{Experimental setup}
\paragraph{Source of squeezing and local oscillator (LO)}
The experimental setup shown in panel b) of Fig.~\ref{fig:scheme} uses a pulsed femtosecond laser operating at telecom wavelengths to generate multi-spectral squeezed light. The second harmonic at \(780\,\mathrm{nm}\) pumps a periodically poled KTP (ppKTP) waveguide, producing a spectrally multimode squeezed state. The waveguide nonlinearity and the spectral bandwidth of the pump create down-converted light with entanglement between the different frequency modes. To measure quadratures in a chosen frequency mode, the LO is spectrally shaped using a $4f$ pulse shaper and subsequently coupled into a second waveguide to approximately reproduce the spatial intensity profile of the signal. A second spatial light modulator (SLM), not represented in the figure, is added to fine-tune the spatial phase profile of the beam to maximize the homodyne detection efficiency. For more details see \cite{RomanRodriguez2024Telecom,oriot2026optimalmultispectralsqueezingdeterministic}.
\paragraph{Optical loop} To create temporal entanglement, we built a loop from a 50:50 beam-splitter, i.e. $t=r=1/\sqrt 2$. According to \eqref{eqn:key_loop_equation}, we thus produce a weighted cluster state with nullifier $\hat{\delta}_{k,\mathbf{f}}= \frac{1}{\sqrt{2}}\hat{p}^\mathrm{out}_{k,\mathbf{f}} - \hat{x}^\mathrm{out}_{k-1,\mathbf{f}} - \hat{x}^\mathrm{out}_{k+1,\mathbf{f}}$. The $100$~MHz repetition rate of the laser imposes an optical path length of approximately $3$~m. A $4f$ optical relay with unit magnification, formed with two lenses of focal length $f=750$~mm, images the loop entry point onto its exit. A photodiode monitors the intensity of the beam circulating in the loop through a 99:1 leak. This signal is used during alignment and for active phase locking. The loop efficiency is $\eta=0.9$, mainly limited by losses and the spatial-mode mismatch between the incident and circulating beams.

\paragraph{Phase stabilization} Active phase stabilization ensures that the LO and pump have a well-defined phase relationship, and that the loop implements the required $\phi=\pi/2$ phase shift. A classical beam, the \emph{seed}, co-propagating with the pump through the waveguide, provides an error signal for both purposes. Parametric amplification is stabilized to maximize the intensity of the seed exiting the waveguide. The loop operating point is identified from the noise spectrum of the homodyne signal (see Supplementary Material, \autoref{sec:spectrum}). The relative phase $\theta$ between the quantum signal and the LO is continuously scanned at $0.8$~Hz, and its value is estimated from their interference signal. An optical chopper with a frequency of 500~Hz periodically blocks the seed beam. During measurements of the quantum signal, the seed is thus blocked while the feedback control signals are held constant. Further details of the stabilization procedure are provided in the Supplementary Material.

\subsection{Covariance matrix tomography}

\paragraph{Acquisition and digital signal processing for quadrature measurements} The homodyne detector described in \cite{Kouadou2026Homodyne} enables pulse-by-pulse quadrature measurements at the laser repetition rate. The amplified homodyne signal is acquired with an oscilloscope, each acquisition containing 20 segments corresponding to different homodyne phases. Each segment is centered on a transition of the chopper wheel sync signal, such that the seed beam is present in its first half and blocked in its second half. The interference signal recorded during the first half is used to estimate the homodyne phase, while a sequence of $K = 15000$ quadrature measurements is extracted from the second half. The quadratures are extracted through digital filtering, which suppresses frequency components outside the band of interest and enables the detection of pulses matched to a previously characterized detector response. A whitening filter calibrated on shot-noise measurements removes weak correlations between adjacent samples introduced by the detection and filtering chain.

\paragraph{Maximum-likelihood tomography} For single-mode tomography in the spectral supermode basis, the LO is shaped to select individual Hermite-Gauss modes (center wavelength of $1559$~nm, width of $12$~nm). For each supermode, five acquisitions at 20 distinct homodyne angles provide a total of $M=100$ measurement configurations and $KM=1.5$~million quadrature samples. The covariance matrix is reconstructed over a temporal window of $W=7$ consecutive pulses. For tomography in the time-frequency basis, we consider $N=6$ frequency bands and $W=5$ adjacent time bins, corresponding to 30 time-frequency optical modes. The 6 frexels are $3$~nm wide, distributed symmetrically about $1559$~nm, and carry equal LO power. Measurements are performed using an overcomplete set of 56 LO spectral profiles, yielding a total of $M=2240$ measurement configurations.

In both cases, the covariance matrix $\Vm_j$ associated with each measurement configuration is related to the full covariance matrix $\Vm$ through

\begin{align}
\Vm_j&=\Pm_j\Vm\Pm_j^T,
\end{align}

where $\Pm_j$ describes the spectral mode and quadrature selected by the LO in a configuration. We reconstruct the covariance matrix by maximizing the likelihood of the measured quadrature samples under the physicality constraint imposed by the uncertainty principle:

\begin{align}
\tilde{\Vm} &= \argmax_{\Vm \text {, s.t. } \Vm+i\Om\succeq0} \mathcal L(\Vm), \qquad \text{with }\\
\mathcal L(\Vm) &=\prod_{j=1}^{M}\prod_{k=1}^{K}
\frac{\exp\left(-\tfrac12\xv_{j,k}^T \Vm_j^{-1}\xv_{j,k}
  \right)}
  {(2\pi)^{W/2}\det(\Vm_j)^{1/2}}.
\end{align}

To solve this optimization problem, we develop a physically constrained expectation-maximization algorithm, detailed in \autoref{sec:mle} of the Supplementary Material, which iteratively yields estimates of increasing likelihood guaranteed to be valid covariance matrices. It is computationally efficient, requiring only a few linear solves and one eigendecomposition per iteration, independently of the number of homodyne measurement samples. For our experimental datasets, convergence is achieved in fewer than 100 iterations. Statistical uncertainties are estimated by sampling the posterior distribution of the covariance matrix using a Gibbs sampler (Supplementary Material, \autoref{sec:bayesian}). The posterior standard deviation of each covariance matrix element is below 0.02 in shot-noise units. Nullifier variances are directly extracted from the reconstructed covariance matrices.

\subsection{Evaluation of reservoir computing protocols}

The reservoir dynamics are simulated with the recurrence equations between blocks of its state covariance matrix, given in the Supplementary Material (\autoref{sec:reservoir}). We also simulate $K$ independent realizations of the measurement statistics through equation \eqref{eqn:reservoir_loop}, sampling the input quadratures from  $\mathcal{N}(0, \Vin)$ and independent vacuum fluctuations to model optical losses. The reservoir observables are then empirical averages $\tilde{\bm\Gamma}_k(l) = \frac{1}{K} \sum_{j=1}^{K} \mathbf{x}^{(j)}_{k} \mathbf{x}^{(j)T}_{k-l}$, as would be computed from experimentally acquired data.

The ideal resource consists of 6 Hermite-Gauss
supermodes with $3$~dB of squeezing, alternating along $\hat{x}$ and $\hat{p}$, expressed in $N = 6$ frexels, entering a loop with $t = 1/\sqrt2$, $\phi = \pi/2$ and $\eta = 1$. The input state $\Vin$, central loop phase $\phi$, and efficiency $\eta$ characterized in \autoref{sec:fit} of the Supplementary Material provide a digital twin of the experimentally generated state.

For the parity check and memory tasks the input is a random sequence, binary or uniform in $[-1, 1]$, applied to all frexels with 20 washout, 200 training and 100 test samples. For the double-scroll task, which aims at predicting the dynamics of a system of three coupled differential equations \cite{Paparelle2025Reservoir}, each of the three variables is mapped to two frexels, with 50 washout, 2500 training and 500 test samples. The NARMA target function is $y_k = 0.3\, y_{k-1} + 0.05\, y_{k-1} \sum_{i=1}^{d} y_{k-i} + 1.5\, u_{k-1} u_{k-d} + 0.1$, with $u_k$ uniform in $[0, 1/2]$, and the same 50, 2500 and 500-sample split. Note that this variant of the NARMA benchmark follows \cite{Henaff2024OpticalPhaseEncoding} and has a non-zero mean. As a baseline, the \emph{General encoding} scheme of Paparelle et al.~\cite{Paparelle2025Reservoir} is simulated without statistical noise with $N = n = 6$. All computations are performed with the \texttt{optical\_qrc} Python package that accompanies~\cite{Paparelle2025Reservoir}.

\begin{acknowledgments}
This project has received funding from the
Agence Nationale de la Recherche through the OQuLus ANR-22-PETQ-0013 and  the NISQ2LSQ ANR-22-PETQ-0006, as well as from the European
Union’s Horizon Europe Framework Programme under
Grant Agreement No. 101114899 (VeriQub).
\end{acknowledgments}

\bibliography{references}

\clearpage
\onecolumngrid
\begin{center}
\textbf{\large Supplementary Material}
\end{center}

\setcounter{section}{0}
\setcounter{subsection}{0}
\setcounter{equation}{0}
\setcounter{figure}{0}
\setcounter{table}{0}
\setcounter{algorithm}{0}
\renewcommand{\theequation}{S\arabic{equation}}
\renewcommand{\thefigure}{S\arabic{figure}}
\renewcommand{\thetable}{S\arabic{table}}
\renewcommand{\thealgorithm}{S\arabic{algorithm}}
\renewcommand{\theHsection}{S.\arabic{section}}
\renewcommand{\theHsubsection}{S.\Alph{subsection}}
\renewcommand{\theHsubsubsection}{S.\Alph{subsection}.\arabic{subsubsection}}
\renewcommand{\theHparagraph}{S.\Alph{subsection}.\arabic{subsubsection}.\arabic{paragraph}}
\renewcommand{\theHequation}{S\arabic{equation}}
\renewcommand{\theHfigure}{S\arabic{figure}}
\renewcommand{\theHtable}{S\arabic{table}}
\renewcommand{\theHalgorithm}{S\arabic{algorithm}}
\renewcommand{\theHproposition}{S\arabic{proposition}}

\subsection{Time-invariant cluster states from a loop}
\subsubsection{Cluster-state nullifier derived from the loop unitary}
\label{sec:nullifier}
As written in the main text, the action of the loop is described by the following equation:
\begin{equation}
    \hat{a}_{k,\mathbf{f}}^\mathrm{loop} = t \hat{a}_{k,\mathbf{f}}^\mathrm{in} + ir\hat{a}_{k - 1, \mathbf{f}}^\mathrm{loop}, \qquad
    \hat{a}_{k,\mathbf{f}}^\mathrm{out} = -r \hat{a}_{k,\mathbf{f}}^\mathrm{in} +it\hat{a}_{k - 1, \mathbf{f}}^\mathrm{loop},
\end{equation}
where $ \hat{a}_{k,\mathbf{f}}^\mathrm{loop}$ is the mode circulating in the loop at time index $k$.
It is convenient to introduce the time delay operator $\DelayOp$ defined as $\DelayOp(\hat{a}_{k,\mathbf{f}})=\hat{a}_{k-1,\mathbf{f}}$, leading to the input-output relation:
\begin{equation}
    \hat{a}_{k,\mathbf{f}}^\mathrm{out} = \frac{-r\mathrm{I}+i\DelayOp}{\mathrm{I}-ir\DelayOp}\hat{a}_{k,\mathbf{f}}^\mathrm{in} \eqdef H(\DelayOp) \hat{a}_{k,\mathbf{f}}^\mathrm{in}
    \label{eqn:loop_input_output}
\end{equation}
We find that:
\begin{equation}
    \left(\DelayOp^2+\frac{it^2}{r}\DelayOp+\mathrm{I}\right)\hat{a}^\mathrm{out}_{k,\mathbf{f}}=-\left(r\mathrm{I} + \frac{1}{r}\DelayOp^2\right) \hat{a}^\mathrm{in}_{k,\mathbf{f}}
\end{equation}
Replacing $\hat{a}_{k,\mathbf{f}}$ by $(\hat{x}_{k,\mathbf{f}} + i\hat{p}_{k,\mathbf{f}}) /2$ we obtain:
\begin{equation}
    \hat{\delta}_{k,\mathbf{f}}  \overset{\mathrm{def}}{=} \frac{t^2}{r}\hat{p}^\mathrm{out}_{k,\mathbf{f}} - \left(\hat{x}^\mathrm{out}_{k-1,\mathbf{f}} + \hat{x}^\mathrm{out}_{k+1,\mathbf{f}}\right)=r\hat{x}^\mathrm{in}_{k+1,\mathbf{f}} + \frac{1}{r} \hat{x}^\mathrm{in}_{k-1,\mathbf{f}}
    \label{eqn:supp_key_loop_equation}
\end{equation}

In the infinite squeezing limit $\xh^\mathrm{in}_{k, \mathbf{f}} = 0$, the nullifier vanishes. For finite squeezing, equation \eqref{eqn:supp_key_loop_equation} gives $\mathrm{Var}\ \hat{\delta}_{k,\mathbf{f}} = (r^2 +  r^{-2})\mathrm{Var}\ \hat{x}^\mathrm{in}_k $. Note that $\frac{1}{\sqrt{r^2 +  r^{-2}}} \hat{\delta}_{k,\mathbf{f}}$ defines a normalized temporal mode, and its variance is thus the same as the input squeezing.

 \subsubsection{Analytical form of the covariance matrix} 
 \label{sec:analytical_covariance_matrix}
 
The goal of this paragraph is to  explicitly compute the terms of the temporal covariance matrix in the single-mode case. As written in the main text, the covariance matrix in \emph{xpxp} convention has the following block-Toeplitz structure:

\begin{equation}
\Vm_{\mathbf{f}} = \begin{pmatrix} \mathbf \Gamma_\mathbf{f, f}(0) & \mathbf \Gamma_\mathbf{f, f}(1) & \mathbf \Gamma_\mathbf{f, f}(2) & \ldots  \\
\mathbf \Gamma_\mathbf{f, f}(1)^T & \mathbf \Gamma_\mathbf{f, f}(0) & \ddots & \ddots \\
\mathbf \Gamma_\mathbf{f, f}(2)^T & \mathbf \Gamma_\mathbf{f, f}(1)^T & \ddots & \ddots  \\
\vdots & \ddots & \ddots & \\
\end{pmatrix}.
\label{eqn:supp_single_mode_covmat}
\end{equation}

In the following, we drop the indices $\mathbf{f,f}$ because we will work with a single frequency mode. The output matrix $\Vm$ can be obtained by transforming the input covariance matrix under the symplectic representation of the unitary implemented by the loop and described by equation \eqref{eqn:loop_input_output}.
\begin{equation}
    \ah_k=H(\mathrm \DelayOp)\ah_k^\mathrm{in} = \frac{-r\mathrm{I}+i\DelayOp}{\mathrm{I}-ir\DelayOp}\ah_k^\mathrm{in}
\end{equation}
We can expand $\ah_k$ as $\ah_k =\sum_j h_j \ah^\mathrm{in}_{k-j}$, where the complex coefficients $h_k$ should be thought of as the impulse response of the loop. Denoting $\mathcal{S}(\Um)$ the symplectic matrix associated with the unitary $\Um$, the vector of quadrature operators $\hat{\mathbf r}$ evolves as:

\begin{equation}
\hat{\mathbf r}_k = \sum_j \mathbf M_j \hat{\mathbf r}^{\mathrm{in}}_{k-j}, \qquad \mathbf M_j = \mathcal{S}(h_j \mathbf I) = \begin{pmatrix}\Real h_j & -\Imag h_j \\ \Imag h_j & \Real h_j\end{pmatrix}
\label{eqn:loop_impulse_response}
\end{equation}

The input states are independent, and thus $\langle \hat{\mathbf r}_i^\mathrm{in} \hat{\mathbf r}_j^{\mathrm{in} T} \rangle = \delta_{ij} \Vm^\mathrm{in}$. It follows that:

\begin{equation}
\mathbf{\Gamma}(k) = \sum_j \mathbf M_j \Vm^\mathrm{in} \mathbf M_{j + k}^T
\end{equation}

Writing the input squeezed states as $\Vm^\mathrm{in} =  \frac{1}{2}(s + s^{-1})\mathbf I + \frac{1}{2}(s - s^{-1})\mathbf Z$, the expression of $\mathbf \Gamma(k)$ involves a sum of terms of the form $\mathbf M_j \mathbf I \mathbf M_{j+k}^T$ that simplify to $\mathbf I \delta_{k,0}$; and a sum of terms in $\mathbf M_j \mathbf Z \mathbf M_{j+k}^T$ which can be expressed from the real and imaginary parts of $g_k = \sum_j h_j h_{j + k}$. Finally,

\begin{equation}
\mathbf{\Gamma}(k) = \frac{1}{2}(s + s^{-1}) \delta_{k,0} \mathbf I + \frac{1}{2}(s - s^{-1}) \begin{pmatrix}\Real g_k & \Imag g_k \\ \Imag g_k & -\Real g_k \end{pmatrix}.
\label{eqn:closed_form_covariance}
\end{equation}
To derive the coefficients $g_k$, we note that $g = h \ast \Tilde{h}$,
with $\Tilde{h}_k = h_{-k}$. As a result, $g$ can be obtained by
taking the inverse Fourier transform of $H(\omega)H(-\omega)$:

\begin{equation}
g_k = \delta_{k0} - \frac{2 t^2}{1 + r^2} (ir)^{|k|}
\end{equation}

Several conclusions can be drawn from this expression. First, correlations across distinct time bins occur only if $(s - s^{-1}) \neq 0$, that is, when the input state is squeezed (or nonthermal if $\Vm^\mathrm{in}$ describes a mixed state). No correlations can therefore be found between different time bins associated with the same frexel. Second, since $\Real g_k = 0$ for odd $k$, measurements of a fixed quadrature, either $\xh$ or $\ph$, will only exhibit sign-alternating correlations between samples separated by an even time lag. More generally, when the loop phase is locked to $\phi$, the correlation term $g_k$ is proportional to $(re^{i\phi})^{|k|}$, thus changing the correlation pattern.

\begin{figure}
\centering
\includegraphics[width=0.7 \textwidth]{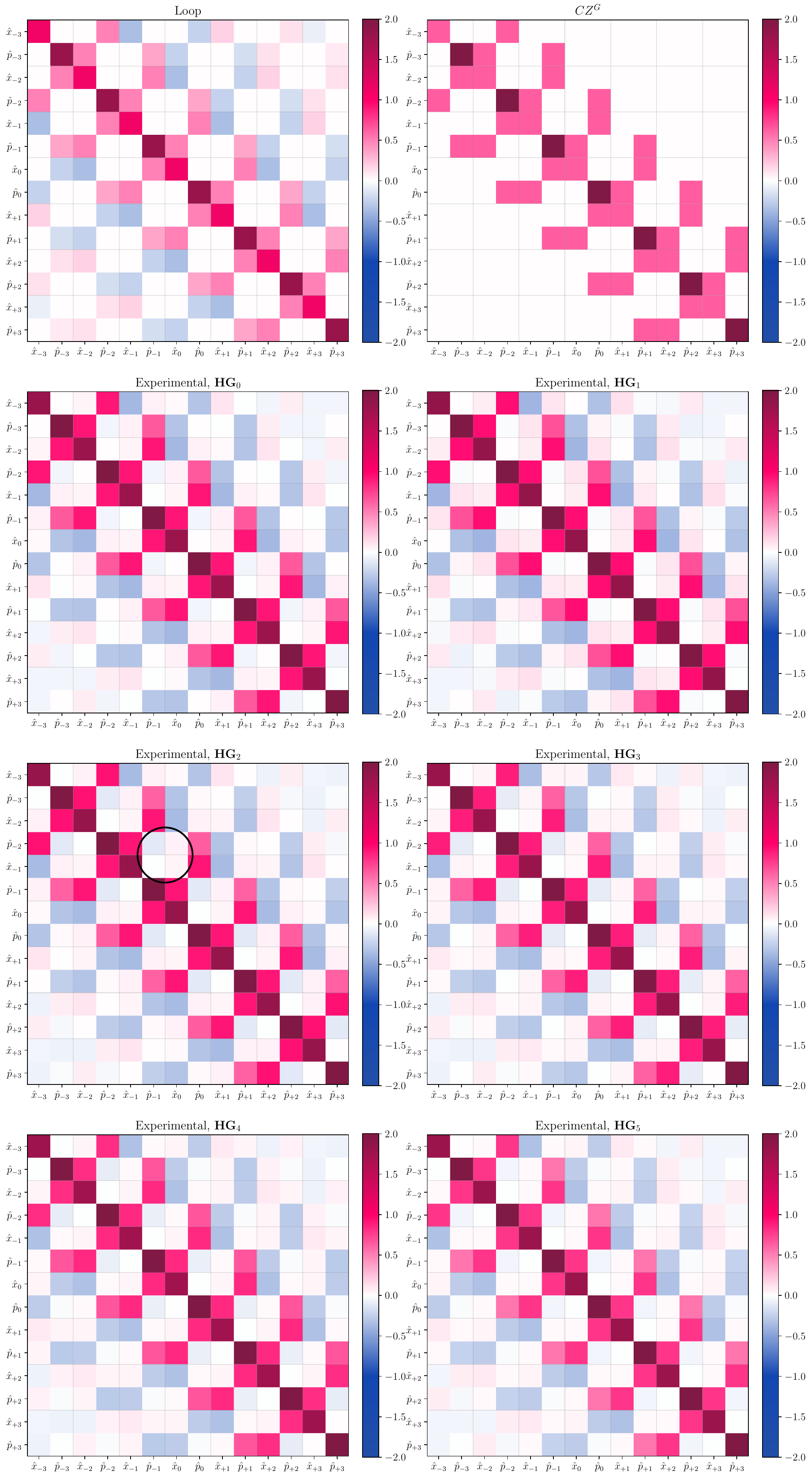}
\caption{In reading order: simulated covariance matrix for an input squeezed state with 3~dB of squeezing, $\eta=1$, $t=1/\sqrt2$; covariance matrix of the ideal single-rail cluster state produced with $C_Z$ gates; and experimentally characterized covariance matrix for the first six supermodes. The circled area highlights spurious correlations, predicted to be null by the theoretical model.}
\label{fig:covariance_theory_HG0_HG5}
\end{figure}

Simulated covariance matrices of the cluster states produced by the loop and by an ideal network of $C_Z$ gates are given in \autoref{fig:covariance_theory_HG0_HG5}, along with the covariance matrices measured for the first six supermodes.

As explained in the main text, the state produced by an ideal network of $C_Z$ gates exhibits short-range correlations, whereas the state produced by the loop exhibits correlations that decay exponentially with time lag, as predicted by equation \eqref{eqn:closed_form_covariance}. These correlations persist in the infinite-squeezing limit. The states produced by the two schemes are therefore different, even in this limit. However, both states share the same nullifiers; the state produced by the loop is referred to in the literature as a cluster-type state.

Compared to the simulated covariance matrix, the measured state is less pure due to optical losses. Some weak unwanted correlations (for example between $\xh_0$ and $\xh_{-1}$) hint at a slight error in the loop phase, and are particularly visible on the $\mathbf{HG}_2$ tomography, as highlighted by the circle in the figure.

\subsubsection{Electronic spectrum}
\label{sec:spectrum}

\begin{figure}
\centering
\includegraphics[width=\textwidth]{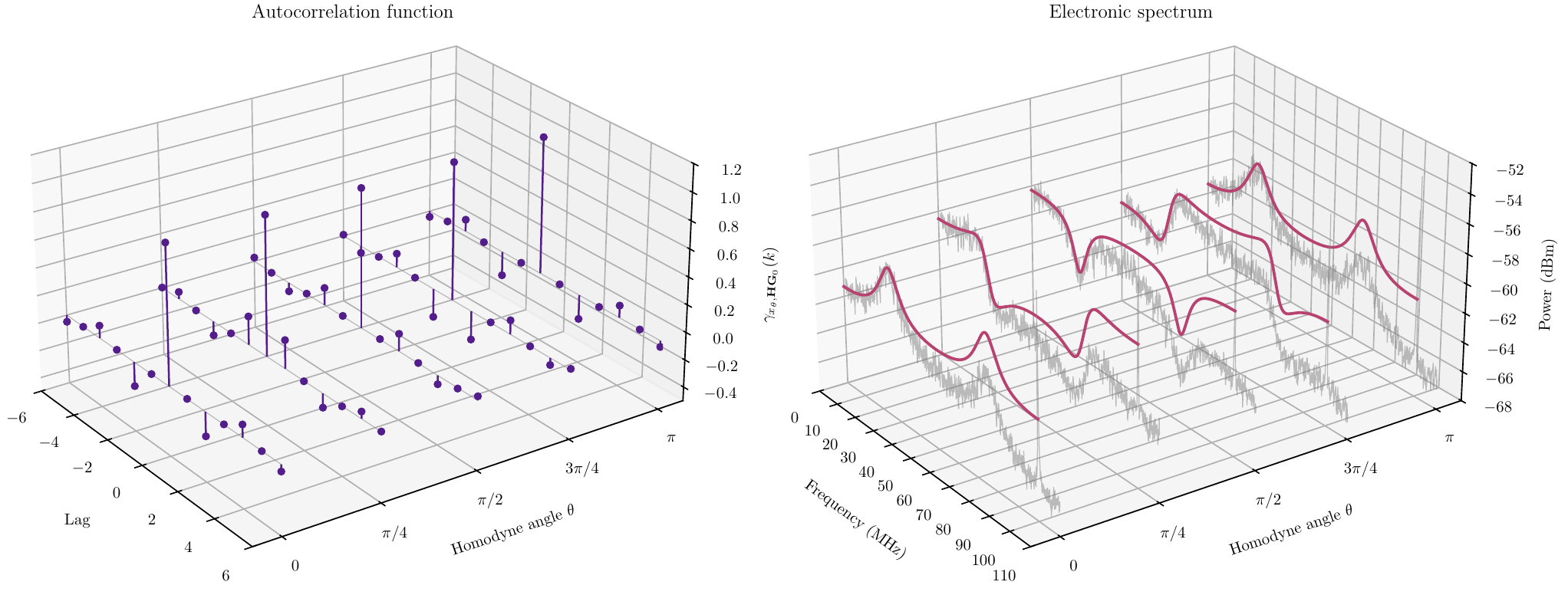}
\caption{Autocorrelation function of the measured quadratures and electronic spectrum of the homodyne signal as a function of the homodyne angle, obtained by simulation. When measuring $\xh$ ($\theta = 0$) or $\ph$ ($\theta = \pi / 2$), sign-alternating correlations are observed between samples separated by an even time lag.}
\label{fig:spectrum_xcorr}
\end{figure}

The spectrum of the homodyne detector's signal relates to the autocorrelation through:

\begin{equation}
S_{x_\theta, \mathbf{f}}(f)
=|H_{HD}(f)|^2 \left(\gamma_{x_\theta, \mathbf{f}}(0)+2\sum_{k=1}^{\infty}\gamma_{x_\theta, \mathbf{f}}(k)\cos(2\pi kf/\tau)\right)
\end{equation}

with $\tau$ the repetition rate of the pulses and $H_{HD}(f)$ the response of the detector. When adjacent pulses are not correlated, $\gamma_{x_\theta, \mathbf{f}}(k) \propto \delta_{k, 0}$, the electronic spectrum is flat in the pass-band of the homodyne detector, all frequencies alternating between squeezing and anti-squeezing in lockstep as $\theta$ is scanned. The entangling loop acts as an all-pass filter, rotating the angle of squeezing as a function of frequency (\autoref{fig:spectrum_xcorr}).

Equation \eqref{eqn:loop_input_output} can be generalized to account for optical losses in the loop and imperfect mode-matching on the beam-splitter, and for any phase shift $e^{i\phi}$ introduced by the loop:

\begin{equation}
    \hat{a}_{k,\mathbf{f}}^\mathrm{out} = \frac{-r\mathrm{I}+e^{i \phi} \DelayOp \sqrt \eta}{\mathrm{I}-e^{i \phi} r\DelayOp\sqrt \eta}\hat{a}_{k,\mathbf{f}}^\mathrm{in}
    \label{eqn:loop_input_output_lossy} = H_\eta(\DelayOp) \hat{a}_{k,\mathbf{f}}^\mathrm{in}
\end{equation}

When $\phi = \pi / 2$, the electronic spectrum contains two points at $f = \tau / 4$ and $3 \tau / 4$ where the squeezing is attenuated, a criterion that can help lock the optical path length of the loop to the required phase shift.

\subsubsection{Other properties of time-invariant cluster states}
\label{sec:properties}
\paragraph{Symmetry of nullifiers} Consider the nullifiers of a time-translation invariant cluster state:

\begin{equation}
\hat{\delta}_k = \hat{p}_k - \sum_{m \neq k} z_{k-m}\hat{x}_m .
\end{equation}
The nullifiers $\hat{\delta}_k$ and $\hat{\delta}_{k'}$ commute, so $[\hat{\delta}_k,\hat{\delta}_{k'}] = 2i(z_{k'-k} - z_{k-k'}) = 0$. It follows that the coefficients must satisfy $z_{k-k'} = z_{k'-k}$, i.e.\ $z_{-j} = z_j$, and the nullifiers can be rewritten as:
\begin{equation}
\hat{\delta}_k = \hat{p}_k - \sum_{m \neq k} z_{k - m}\hat{x}_{m} = \hat{p}_k - \sum_{j \neq 0} z_{j}\hat{x}_{k - j} = \hat{p}_k - \sum_{j > 0} z_{j}(\hat{x}_{k - j} + \hat{x}_{k + j}) .
\end{equation}

\paragraph{Covariance matrix structure} Let us consider $k\neq k'$ and
\begin{equation}
\hat a_k = \sum_j h_j\hat a^{\mathrm{in}}_{k-j}.
\end{equation}
Since the input modes are independent, identical, and have zero mean,
\begin{equation}
\left\langle
\hat a^{\mathrm{in}}_m
\hat a^{\mathrm{in}\dagger}_{m'}
\right\rangle
=
\left\langle
\hat a^{\mathrm{in}}_0
\hat a^{\mathrm{in}\dagger}_0
\right\rangle
\delta_{mm'}.
\end{equation}
Moreover, since the lossless loop implements a unitary transformation, the output modes satisfy the same canonical commutation relations as the input modes:
\begin{equation}
\delta_{kk'}
= [\hat a_k,\hat a_{k'}^\dagger]
= \sum_{j,l} h_j h_l^{*}
[\hat a^{\mathrm{in}}_{k-j},\hat a^{\mathrm{in}\dagger}_{k'-l}]
= \sum_j h_jh_{j+k'-k}^{*}.
\end{equation}
It follows that
\begin{align}
\langle \hat a_k\hat a_{k'}^\dagger\rangle
&= \sum_{j,l} h_j h_l^{*}
\left\langle
\hat a^{\mathrm{in}}_{k-j}
\hat a^{\mathrm{in}\dagger}_{k'-l}
\right\rangle \\
&= \left\langle
\hat a^{\mathrm{in}}_0
\hat a^{\mathrm{in}\dagger}_0
\right\rangle
\sum_j h_j h_{j+k'-k}^{*} \\
&= \left\langle
\hat a^{\mathrm{in}}_0
\hat a^{\mathrm{in}\dagger}_0
\right\rangle
\delta_{kk'}.
\end{align}
Therefore, for $k\neq k'$, $\langle \hat a_k\hat a_{k'}^\dagger\rangle=0$, which implies
\begin{align}
\langle \hat x_k\hat x_{k'}\rangle
+\langle \hat p_k\hat p_{k'}\rangle &= 0, \\
\langle \hat x_k\hat p_{k'}\rangle
-\langle \hat p_k\hat x_{k'}\rangle &= 0.
\label{eqn:covariance_structure}
\end{align}
These constraints explain why the off-diagonal blocks of the covariance matrix have the form
$\begin{pmatrix}
    a&b\\
    b&-a
\end{pmatrix}$.

This is of practical consequence for tomography: when all the time-bins in a window are measured with the same homodyne phase $\theta$, the correlations between two bins $k \neq k'$ only give access to $\langle \xh_k\xh_{k'}\rangle$, $\langle \ph_k\ph_{k'}\rangle$, and to the symmetric combination $\langle \xh_k\ph_{k'}\rangle+\langle \ph_k\xh_{k'}\rangle$, but not to $\langle \xh_k\ph_{k'}\rangle-\langle \ph_k\xh_{k'}\rangle$. Since equation \eqref{eqn:covariance_structure} constrains this combination to 0, a common phase for adjacent bins is sufficient to reconstruct the full covariance matrix, and the phase of the local oscillator does not need to be controlled independently from one time bin to the next.

This property no longer holds when the loop is not unitary, for example in the presence of losses: the sum over the coefficients $h_j$ alone no longer equals $\delta_{kk'}$, and $\langle \hat a_k\hat a_{k'}^\dagger\rangle$ no longer vanishes for $k\neq k'$. It takes a residual value, proportional to the mean photon number of the input state and to a factor of the form $1-\eta+o(1-\eta)$, which decays with the time lag. For $\phi=\pi/2$, this value is real at even lags and imaginary at odd lags. At even lags, it therefore only affects $\langle \xh_k\xh_{k'}\rangle+\langle \ph_k\ph_{k'}\rangle$, which our measurements capture. At odd lags, it only affects $\langle \xh_k\ph_{k'}\rangle-\langle \ph_k\xh_{k'}\rangle$, which can only be determined by measurements in which the phase of the local oscillator is varied rapidly from one time bin to the next. Our current experimental setup does not allow such modulations, and this combination is thus set to 0 in the reconstructed covariance matrices, which leads to a relative error of the order of $1-\eta=10\%$. Note that this choice leaves the nullifier variances unchanged, since they only involve elements of the form $\langle \xh_k\ph_{k'}\rangle+\langle \ph_k\xh_{k'}\rangle$.

\subsection{Maximum-likelihood tomography of multimode Gaussian states with the EM algorithm}
\label{sec:mle}

This section presents step by step a tomography method for multimode Gaussian states from homodyne measurements. The proposed method does not rely on black-box numerical optimization and iteratively provides estimates of increasing likelihood which are valid covariance matrices. It is computationally efficient, requiring only a few linear solves and one eigendecomposition per iteration, independently of the number of homodyne measurement samples. The chosen framework is a well-known statistical estimation technique that can be extended to handle missing data or loss models, and offers a bridge to Bayesian methods.

\subsubsection{Problem statement}

We consider a system of $N$ bosonic modes with annihilation operators $\hat{\mathbf a}=(\hat a_1,\ldots,\hat a_N)^T$ and quadratures $\rv=(\hat x_1,\hat p_1,\ldots,\hat x_N,\hat p_N)^T$ (with the \emph{xpxp} ordering). A zero-mean Gaussian state is completely characterized by its $2N\times2N$ covariance matrix $\Vm$, of elements $v_{ij}=\tfrac12\langle\{\hat r_i,\hat r_j\}\rangle$.

\paragraph{Measured modes.} In configuration $j\in 1..M$, $W$ orthonormal modes $\hat{\mathbf a}_j=\Um_j\hat{\mathbf a}$ are measured simultaneously by homodyne detection, where $\Um_j$ is of size $W\times N$ with $\Um_j\Um_j^\dagger=\Id_W$. The transformed quadratures are:

\begin{equation}
\rv_j=\mathcal S(\Um_j)\rv,\qquad
\mathcal S(\Um)=\Real\Um\otimes\Id_2+\Imag\Um\otimes\begin{pmatrix}0&-1\\1&0\end{pmatrix}
\end{equation}

Homodyne detection of mode $\mathbf u$ at phase $\theta$ measures $\hat x_{\mathbf u}\cos\theta+\hat p_{\mathbf u}\sin\theta$. The phase can be absorbed into the mode by multiplying its row in $\Um_j$ by $e^{-i\theta}$, so we can restrict ourselves to measurements of $\hat x$ quadratures. With $\mathbf R_x=\Id_W\otimes(1\;\,0)$, the measured operators are
\begin{equation}
\xvh_j=\Pm_j\rv,\qquad \Pm_j=\mathbf R_x\mathcal S(\Um_j)\in\mathbb R^{W\times 2N}.
\end{equation}

\paragraph{Data and likelihood.} 

For each configuration indexed by $j$, $K$ i.i.d.\ shots $\xv_{j,k}\in\mathbb{R}^W$ are collected. They are distributed according to a zero-mean multivariate Gaussian distribution of covariance matrix $\Vm_j$. $\Vt_j$ is the empirical covariance matrix formed from these observations:

\begin{equation}
\xv_{j,k}\sim\Normal(\mathbf 0,\Vm_j),\qquad \Vm_j=\Pm_j\Vm\Pm_j^T,\qquad
\Vt_j=\frac{1}{K}\sum_{k=1}^K\xv_{j,k}\xv_{j,k}^T .
\end{equation}

Each configuration provides at most $W(W+1)/2$ second moments, and $\Vm$ contains $N(2N+1)$ unknown coefficients. For the family $\{\Pm_j\}$ to be tomographically complete, the map $\Vm\mapsto\{\Pm_j\Vm\Pm_j^T\}_j$ must be injective. The log-likelihood of all measurements is
\begin{align}
  \ell(\Vm) = \log \prod_{j=1}^{M}\prod_{k=1}^{K} p(\xv_{j, k} | \Vm)
  &= \log \prod_{j=1}^{M}\prod_{k=1}^{K}
  \frac{\exp\left(-\tfrac12\xv_{j,k}^T \Vm_j^{-1}\xv_{j,k}
  \right)}
  {(2\pi)^{W/2}\det(\Vm_j)^{1/2}} \\
  &= -\frac{1}{2}\sum_{j=1}^{M}K
  \left[
    W\log(2\pi)+\log\det\Vm_j
    +\Tr(\Vm_j^{-1}\widetilde{\Vm}_j)
  \right].
  \label{eqn:log_likelihood}
\end{align}

\paragraph{Physicality constraint.} The canonical commutation relations $[\hat r_j,\hat r_k]=2i\Omega_{jk}$, with $\Om=\bigoplus_{n=1}^N\left(\begin{smallmatrix}0&1\\-1&0\end{smallmatrix}\right)$, and the Robertson–Schrödinger uncertainty relation enforce

\begin{equation}
\Vm+i\Om\succeq 0.
\label{eqn:physicality_contraint}
\end{equation}

$\Vm\succ 0$ admits a Williamson decomposition \cite{Houde2024Matrices}:

\begin{equation}
\Vm=\mathbf S \mathbf D \mathbf S^T, \qquad \text{ with } \mathbf D = \left[ \bigoplus_{n=1}^{N}\nu_n\Id_2 \right], \qquad \mathbf S\Om\mathbf S^T=\Om.
\label{eqn:williamson}
\end{equation}

The physicality condition is then equivalent to $\nu_n \geq 1$. Our goal is to find the physical maximum-likelihood estimate, i.e. the maximizer of $\ell(\Vm)$ subject to \eqref{eqn:physicality_contraint}. Note that $-\ell$, to be minimized, is not a convex function of $\Vm$.

\subsubsection{A latent-variable formulation}
\label{sec:latent_variable}

One could simulate the observations $\xv_{j, k}$ in two equivalent ways:

\begin{enumerate}[label=(\roman*)]
\item draw directly $\xv_{j,k}\sim\Normal(\mathbf 0,\Pm_j\Vm\Pm_j^T)$; or
\item draw a full multimode phase-space vector $\yv_{j,k}\sim\Normal(\mathbf 0,\Vm)$ and project it: $\xv_{j,k}=\Pm_j\yv_{j,k}$.
\end{enumerate}

This is because, for a Gaussian distribution, marginalizing corresponds directly to an orthogonal projection of its mean vector and covariance matrix. The $\yv_{j,k}$ do not have a physical meaning, since non-commuting quadratures cannot be jointly measured. They are a mere data-augmentation device that casts tomography as a missing-data problem: if the latent data $\Ym=(\yv_{j,k})$ were available, the problem would be trivial, the log-likelihood

\begin{equation}
\log p(\Ym|\Vm)=-\frac{KM}{2}\Big[\log\det\Vm+\Tr\big(\Vm^{-1}\mathbf T\big)\Big]\plusc,
\qquad \mathbf T=\frac1{KM}\sum_{j,k}\yv_{j,k}\yv_{j,k}^T,
\label{eqn:complete}
\end{equation}

being maximized by the sample covariance, $\Vm=\mathbf T$. Starting from a current guess of $\Vm$, the Expectation-Maximization (EM)~\cite{Dempster1977EM} algorithm alternates between inferring from $\Xm$ how the latent variables should be distributed, as summarized by their second moments $\mathbf T$; and re-estimating $\Vm$ from $\mathbf T$, as if the latent data had actually been measured:

\begin{align}
\text{E-step:}\quad & Q(\Vm | \Vm^{(t)}) = \mathbb E_{\Ym | \Xm, \Vm^{(t)}}\big[\log p(\Xm, \Ym | \Vm)\big],\\
\text{M-step:}\quad & \Vm^{(t+1)} = \argmax_{\Vm} Q(\Vm | \Vm^{(t)})
\end{align}

In the constrained-EM variant, the M-step is performed under a constraint in parameter space, here the physicality constraint of \eqref{eqn:physicality_contraint}.

\subsubsection{Unconstrained EM algorithm}

\paragraph{E-step} At the current iterate $\Vm^{(t)}$, latent and observed data are jointly Gaussian:
\begin{equation}
\begin{pmatrix}\yv_{j,k}\\\xv_{j,k}\end{pmatrix}\sim\Normal\left[\mathbf 0,\begin{pmatrix}\Vm^{(t)}&\Vm^{(t)}\Pm_j^T\\\Pm_j\Vm^{(t)}&\Vm^{(t)}_j\end{pmatrix}\right],\qquad\Vm_j^{(t)}=\Pm_j\Vm^{(t)}\Pm_j^T .
\end{equation}

The conditional distribution of $\yv_{j,k}$ given the measurements is therefore:

\begin{align}
  \yv_{j,k} | \xv_{j,k},\Vm^{(t)} &\sim\Normal(\bm\mu_{j,k}^{(t)},\mathbf C_j^{(t)}),\\
  \bm\mu_{j,k}^{(t)}&=\mathbf G_j^{(t)}\xv_{j,k}, \label{eqn:posterior_mean}\\
  \mathbf C_j^{(t)} &=\Vm^{(t)}-\mathbf G_j^{(t)}\Vm^{(t)}_j \big[\mathbf G_j^{(t)}\big]^T\\
  \mathbf G_j^{(t)}&=\Vm^{(t)}\Pm_j^T\big[\Vm^{(t)}_j\big]^{-1}
\label{eqn:posterior_cov}
\end{align}

The posterior mean $\bm\mu_{j,k}^{(t)}$ is the minimum-mean-square-error linear reconstruction of the unobserved modes and quadratures, and the conditional covariance $\mathbf C_j^{(t)}$ quantifies the uncertainty of this reconstruction. In particular, an important quantity (the posterior second moment of the latent data) is:

\begin{equation}
\mathbb E[ \yv_{j,k}\yv_{j,k}^T  | \xv_{j,k},\Vm^{(t)}] =\mathbf C_j^{(t)} +\bm\mu_{j,k}^{(t)}[\bm\mu_{j,k}^{(t)}]^T.
\label{eqn:posterior_second_moment}
\end{equation}

The expected log-likelihood $Q(\Vm|\Vm^{(t)})$ is thus:

\begin{align}
Q(\Vm|\Vm^{(t)})
&=\mathbb E_{\Ym|\Xm,\Vm^{(t)}}\big[\log p(\Ym|\Vm)\big]\nonumber\\
&=-\frac{KM}{2}\log\det\Vm-\frac12\sum_{j,k}\mathbb E\big[\yv_{j,k}^T\Vm^{-1}\yv_{j,k}\big|\xv_{j,k},\Vm^{(t)}\big]\plusc\nonumber\\
&=-\frac{KM}{2}\log\det\Vm-\frac12\sum_{j,k}\Tr\Big(\Vm^{-1}\mathbb E\big[\yv_{j,k}\yv_{j,k}^T\big|\xv_{j,k},\Vm^{(t)}\big]\Big)\plusc\nonumber\\
&=-\frac{KM}{2}\log\det\Vm-\frac12\sum_{j,k}\Tr\Big(\Vm^{-1}\big(\mathbf C_j^{(t)} +\bm\mu_{j,k}^{(t)}[\bm\mu_{j,k}^{(t)}]^T\big)\Big)\plusc\nonumber\\
&=-\frac{KM}{2}\Big[\log\det\Vm+\Tr\big(\Vm^{-1}\Tbar^{(t)}\big)\Big]\plusc,
\label{eqn:e_step_q}
\end{align}
where $\Tbar^{(t)}$ is:
\begin{equation}
\Tbar^{(t)}=\frac1{KM}\sum_{j,k}\Big(\mathbf C_j^{(t)} +\bm\mu_{j,k}^{(t)}[\bm\mu_{j,k}^{(t)}]^T\Big)=\frac1M\sum_{j=1}^M\Big(\mathbf C_j^{(t)}+\mathbf G_j^{(t)}\Vt_j\big[\mathbf G_j^{(t)}\big]^T\Big).
\label{eqn:e_step_tbar}
\end{equation}

$Q$ has the same form as a fully observed Gaussian log-likelihood with sample covariance $\Tbar^{(t)}$, hence $\Vm^{(t+1)}=\Tbar^{(t)}$. Substituting $\mathbf C_j$ gives

\begin{equation}
\Vm^{(t+1)}=\Vm^{(t)}+\frac1M\sum_{j=1}^M\mathbf G^{(t)}_j\big(\Vt_j-\Vm_j^{(t)}\big)\big[\mathbf G_j^{(t)}\big]^T .
\label{eqn:em_update}
\end{equation}

We note that for scalar homodyne measurements $W=1$, the full EM update rule can be rewritten, with the notations of Řeháček et al. \cite{Rehcek2009MLEGaussian}, as:

\begin{equation}
\Vm^{(t+1)}=\Vm^{(t)}+\frac{1}{KM}\Vm^{(t)}[\mathbf R^{(t)}-\mathbf D^{(t)}] \Vm^{(t)}
\end{equation}

The fixed point of this iteration satisfies $\mathbf R = \mathbf D$, the same extremal equation mentioned by Řeháček et al. Unlike the multiplicative update rule they propose, which follows Lvovsky's $R\rho R$ scheme~\cite{Lvovsky2004Tomo,Lin2021Cover}, EM increases the likelihood at each iteration. The matrices $\Vm^{(t)}$ remain positive definite, but nothing forces them to be physical.

\subsubsection{Symplectic eigenvalue clipping}
\label{sec:physical_corrections}
\paragraph{Correcting an unphysical estimate.} Finite-size effects or noise can yield unphysical estimates, even when characterizing impure states whose true symplectic eigenvalues are expected to be strictly greater than one. Gerke et al. reported this issue in \cite{Gerke2015MultipartiteEntanglement} and proposed adding the least amount of uniform noise to $\Vm$ that nudges it towards physicality. Leppäjärvi et al. later proved in \cite{Leppajarvi2024RandomGaussianStates} that this correction is actually a projection onto the physical set in the sense of the operator norm. Shchukin and van Loock proposed another correction method in \cite{Shchukin2016Quantum}: find the nearest physical matrix according to a max-norm weighted by the measurement uncertainties, a problem that translates into a semidefinite program (SDP) \cite{Shchukin2016Quantum,Shchukin2026Optimization}. Other works restrict the estimation to physical matrices from the outset~\cite{Mele2025Learning,Roh2026Tomo}. We instead propose to correct the anomalous symplectic eigenvalues:
\begin{equation}
C^{\mathrm{clip}}(\Vm)=\mathbf S\max(\mathbf D,\Id)\mathbf S^T .
\end{equation}

Since the Williamson decomposition of a covariance matrix effectively provides a procedure for engineering a state, starting from a collection of thermal modes transformed by linear optics and squeezing \cite{Treps2020ModesStates}, clipping the symplectic eigenvalues is equivalent to adding the least amount of noise that makes the state physical while preserving these transformations. This procedure can also be seen as a continuous-variable analogue of the eigenvalue correction of Smolin et al.~\cite{Smolin2012MLE}, which yields the maximum-likelihood density matrix. 

\paragraph{Computation and properties of symplectic eigenvalue clipping} \begin{proposition}[Computation without explicit Williamson decomposition]
\label{prop:compute}
Let $\bm\Psi=\Vm^{-1/2}\Om\Vm^{-1/2}$ and diagonalize $-\bm\Psi^2=\mathbf U\bm\Lambda\mathbf U^T$. Then $\bm\Lambda=\bigoplus_n\nu_n^{-2}\Id_2$ and
\begin{equation}
C^{\mathrm{clip}}(\Vm)=\Vm^{1/2}\mathbf U\max\big(\bm\Lambda^{1/2},\Id\big)\mathbf U^T\Vm^{1/2}.
\end{equation}
\end{proposition}
\begin{proof}
$\bm\Psi$ is real, antisymmetric and invertible. Since $\Vm^{1/2}(i\Om\Vm)\Vm^{-1/2}=i\Vm^{1/2}\Om\Vm^{1/2}=-i\bm\Psi^{-1}$, $-i\bm\Psi^{-1}$ is similar to $i\Om\Vm$, whose eigenvalues are $\pm\nu_n$. Hence $\Hm=-\bm\Psi^2=\bm\Psi^T\bm\Psi$ is symmetric, positive definite, with eigenvalues $\nu_n^{-2}$. Inserting identities,
\begin{equation}
\Vm=\Vm^{1/2}\mathbf U\bm\Lambda^{1/4}\bm\Lambda^{-1/2}\bm\Lambda^{1/4}\mathbf U^T\Vm^{1/2}
=\mathbf G\Big[\bigoplus_n\nu_n\Id_2\Big]\mathbf G^T,\qquad\mathbf G=\Vm^{1/2}\mathbf U\bm\Lambda^{1/4},
\end{equation}
which reveals the symplectic eigenvalues. Replacing $\nu_n$ by $\max(\nu_n,1)$ in the inner direct sum gives

\begin{align}
    \bm\Lambda^{1/4}\max(\bm\Lambda^{-1/2},\Id)\bm\Lambda^{1/4}=\max(\bm\Lambda^{1/2},\Id).
\end{align} Here, $\mathbf G$ is not necessarily symplectic: the correction procedure we propose ignores the basis information needed to construct the full Williamson decomposition, while still reaching the space in which the symplectic eigenvalues can be clipped.
\end{proof}

\begin{proposition}[Symplectic clipping as a maximum-likelihood physical estimate]
\label{prop:clip}
Let $\mathbf T$ be real, symmetric and positive definite. Then
\begin{equation}
\argmin_{\mathbf W+i\Om\succeq0}\Big[\log\det\mathbf W+\Tr\big(\mathbf W^{-1}\mathbf T\big)\Big]=C^{\mathrm{clip}}(\mathbf T).
\label{eqn:clip_mle}
\end{equation}
\end{proposition}
As a corollary, if $\yv_1,\ldots,\yv_K\sim\Normal(\mathbf 0,\mathbf W)$ are observed, the physical maximum-likelihood estimate of $\mathbf W$ is $C^{\mathrm{clip}}$ of their sample covariance. Equivalently, $C^{\mathrm{clip}}(\mathbf T)$ is the physical $\mathbf W$ that minimizes $\DKL\big(\Normal(\mathbf 0,\mathbf T)\|\Normal(\mathbf 0,\mathbf W)\big)$.
\begin{proof}
Let $d_1(\mathbf A)\le\dots\le d_N(\mathbf A)$ be the symplectic eigenvalues of $\mathbf A\succ0$ sorted in ascending order. A symplectic analogue of von Neumann's trace inequality~\cite[Theorem~8]{Jain2026VonNeumann} states that $\Tr(\mathbf A\mathbf B)\ge2\sum_{n}d_n(\mathbf A)d_{N+1-n}(\mathbf B)$. Let $\nu_1\le\dots\le\nu_N$ be the symplectic eigenvalues of $\mathbf T=\mathbf S[\bigoplus_n\nu_n\Id_2]\mathbf S^T$, and $1\le\lambda_1\le\dots\le\lambda_N$ those of a physical $\mathbf W$. Since $d_n(\mathbf W^{-1})=1/\lambda_{N+1-n}$,
\begin{equation}
\Tr(\mathbf W^{-1}\mathbf T)\ge2\sum_{n=1}^N\frac{\nu_n}{\lambda_n}.
\end{equation}
The bound can be attained by choosing a $\mathbf W_{\bm\lambda}=\mathbf S[\bigoplus_n\lambda_n\Id_2]\mathbf S^T$, built from the same symplectic $\mathbf S$ matrix as $\mathbf T$ and a different set of eigenvalues $\bm\lambda$. Adding $\log\det\mathbf W=2\sum_n\log\lambda_n$, the optimization problem stated in \eqref{eqn:clip_mle} reduces to
\begin{equation}
\min_{1\le\lambda_1\le\dots\le\lambda_N}\;2\sum_{n=1}^N\Big(\log\lambda_n+\frac{\nu_n}{\lambda_n}\Big).
\end{equation}
Each term is minimized by $\lambda_n=\nu_n$, and the constraint $\lambda_n\ge1$ gives $\lambda_n^\star=\max(\nu_n,1)$. These values are ordered, so the constraint $1\le\lambda_1\le\dots\le\lambda_N$ is satisfied, and the solution is indeed $C^{\mathrm{clip}}(\mathbf T)$.
\end{proof}

\subsubsection{Constrained-EM algorithm}

The EM algorithm increases the likelihood at each iteration because, for any $\Vm$,

\begin{equation}
\ell(\Vm)-\ell(\Vm^{(t)})\;\ge\;Q(\Vm|\Vm^{(t)})-Q(\Vm^{(t)}|\Vm^{(t)})
\label{eqn:em_inequality}
\end{equation}

For this to hold under the physicality constraint \eqref{eqn:physicality_contraint}, the M-step must maximize $Q(\cdot|\Vm^{(t)})$ under this same constraint. According to \eqref{eqn:e_step_q}, $Q$ is the Gaussian likelihood of the pseudo-sample covariance $\Tbar^{(t)}$, so proposition~\ref{prop:clip} gives the constrained M-step:
\begin{equation}
\Vm^{(t+1)}=\argmax_{\Vm+i\Om\succeq0}Q(\Vm|\Vm^{(t)})=C^{\mathrm{clip}}\big(\Tbar^{(t)}\big)
\label{eqn:constrained_M}
\end{equation}

A few remarks are in order. First, symplectic clipping, and not another correction, must be used with constrained-EM: the various correction schemes introduced in \autoref{sec:physical_corrections} do not maximize $Q$ over the physical set and can thus make the right-hand side of \eqref{eqn:em_inequality} negative. Similarly, clipping the output of unconstrained EM iterations yields a physical matrix, but not the constrained maximum-likelihood estimate. Provided the initial estimate $\Vm^{(0)}$ is physical (e.g. vacuum in all modes), every iterate remains physical, and the likelihood is non-decreasing. However, as $-\ell$ is not convex, fixed points of the iteration are not guaranteed to be global maxima.

\subsubsection{Implementation and relation to moment-matching}

The E-step involves the input data only through $\frac{1}{K}\sum_k\bm\mu_{j,k}^{(t)}\big[\bm\mu_{j,k}^{(t)}\big]^T=\mathbf G_j\Vt_j\mathbf G_j^T$, and only the second moments $\Vt_j$ need to be known.
The cost per iteration is thus independent of $K$, with time-complexity $\mathcal{O}(MWN^2) + \mathcal{O}(N^3)$, the first term covering the computation of $\Tbar$ and the second the symplectic eigenvalue clipping.

As a final remark, the Gaussian log-likelihood \eqref{eqn:log_likelihood} can also be written:

\begin{equation}
\ell(\Vm)=-\frac K2\sum_{j=1}^M\DST\big(\Vt_j,\Vm_j\big)\plusc 
\label{eqn:stein}
\end{equation}

$\DST$ is the Stein divergence (also known as the matrix Itakura-Saito distance) with $\DST(\Vt,\Vm)=2\DKL\big(\Normal(\mathbf 0,\Vt)\|\Normal(\mathbf 0,\Vm)\big)$. Maximum-likelihood estimation can be interpreted as minimizing the sum of Stein divergences between the empirical covariance matrices $\Vt_j$ and those predicted by the model, and the link to other moment-matching methods (such as the generalized method of moments \cite{Hansen1982MOM}), which employ a different distance metric, is to be explored in future work.

\begin{algorithm}[H]
\caption{Physically constrained EM for Gaussian state covariance tomography}
\label{alg:em_full}
\begin{algorithmic}[1]
\Require measured covariances $\Vt_j=\frac1K\sum_k\xv_{j,k}\xv_{j,k}^T$ and projectors $\Pm_j$, $j=1,\dots,M$; physical initial guess $\Vm^{(0)}$ (e.g.\ $\Id$)
\Repeat
  \For{$j=1,\dots,M$} \Comment{E-step}
    \State $\Vm_j\gets\Pm_j\Vm^{(t)}\Pm_j^T$
    \State $\mathbf G_j\gets\Vm^{(t)}\Pm_j^T\Vm_j^{-1}$
  \EndFor
  \State $\Tbar\gets\Vm^{(t)}+\frac1M\sum_j\mathbf G_j\big(\Vt_j-\Vm_j\big)\mathbf G_j^T$ \Comment{M-step}
  \State $\bm\Psi\gets\Tbar^{-1/2}\Om\Tbar^{-1/2}$;\quad $-\bm\Psi^2=\mathbf U\bm\Lambda\mathbf U^T$ 
  \State $\Vm^{(t+1)}\gets\Tbar^{1/2}\mathbf U\max\big(\bm\Lambda^{1/2},\Id\big)\mathbf U^T\Tbar^{1/2}$ \Comment{Symplectic clipping of $\Tbar$}
  \State $t\gets t+1$
\Until{$\ell(\Vm^{(t)})-\ell(\Vm^{(t-1)})<\varepsilon$}
\State \Return $\Vm^{(t)}$
\end{algorithmic}
\end{algorithm}

The optimization routine, summarized in algorithm \autoref{alg:em_full}, is implemented using the JAX library for accelerated numerical computation, and is available on GitHub \cite{Gillet2026Ghost}.

\subsubsection{A simple Bayesian extension}
\label{sec:bayesian}

The method presented so far aims to find a unique, optimal estimate of $\Vm$ that best explains the data. Bayesian methods instead focus on the posterior probability $p(\Vm|\Xm)\propto p(\Xm|\Vm)\pi(\Vm)$, which describes how our prior beliefs about $\Vm$, modeled by $\pi(\Vm)$, should be updated after having observed the data $\Xm$. The normalization factor of $p(\Vm|\Xm)$ is in the most general case intractable, so one rather seeks to obtain samples from it, from which can be derived a central estimate, error bars, and credible intervals on any parameter derived from $\Vm$ (such as a nullifier variance or an entanglement witness). We consider here the simplest prior, the Jeffreys prior restricted to a physical covariance matrix, $\pi(\Vm)\propto(\det\Vm)^{-(2N+1)/2}\mathbf 1_{\Vm+i\Om\succeq0}$. Note that this is an improper prior.

The latent data formulation of \autoref{sec:latent_variable} suggests the use of data-augmented Gibbs sampling \cite{Tanner1987DataAugmentation}, which alternates sampling from the two conditional distributions $p(\Ym|\Xm,\Vm)$ and $p(\Vm|\Ym,\Xm)=p(\Vm|\Ym)$. The sampled pairs $(\Ym^{(t)},\Vm^{(t)})$ form a Markov chain whose stationary distribution is the posterior, and after some burn-in iterations, the samples $\Vm^{(t)}$ can be used as samples of $p(\Vm|\Xm)$. In our case, the two Gibbs steps involve the same quantities as the EM algorithm, with sampling used in place of averaging and maximizing:

\begin{enumerate}
\item Draw $\yv_{j,k}^{(t+1)}\sim\Normal(\bm\mu_{j,k}^{(t)},\mathbf C_j^{(t)})$, with $\bm\mu_{j,k}^{(t)}$ and $\mathbf C_j^{(t)}$ computed from $\Vm^{(t)}$ according to \eqref{eqn:posterior_cov}.
\item Draw $\Vm^{(t+1)}\sim p(\Vm|\Ym^{(t+1)})\propto p(\Ym^{(t+1)}|\Vm)\pi(\Vm)$. Without the physicality constraint, \eqref{eqn:complete} and the Jeffreys prior give an inverse-Wishart distribution \cite[Section 3.6]{Gelman2013BayesianDataAnalysis} in terms of the scatter matrix $\mathbf S^{(t+1)}=\sum_{j,k}\yv_{j,k}^{(t+1)}\big[\yv_{j,k}^{(t+1)}\big]^T$:
\begin{equation}
\Vm^{(t+1)}|\Ym^{(t+1)}\sim\mathcal{IW}\big(KM,\mathbf S^{(t+1)}\big).
\end{equation}
\end{enumerate}

With the physicality constraint, step (2) becomes an inverse-Wishart distribution truncated to the physical region, which can still be naively sampled by rejection: draws are repeated until the constraint $\Vm+i\Om\succeq0$ is satisfied. When the smallest symplectic eigenvalue of the state is far above $1$ compared to the spread $O(1/\sqrt{KM})$, almost every sampled covariance matrix is accepted, but for pure states close to the boundary of the prior or with scarce data, the acceptance rate will drop to 0 and no samples will be generated.

We also stress that the Jeffreys prior is non-informative and was chosen for convenience and the simplicity of the derivations. It does not aim to capture any information about the structure of $\Vm$, plausible squeezing levels and losses in our light source.

\begin{figure}
    \centering
    \includegraphics[width=\textwidth]{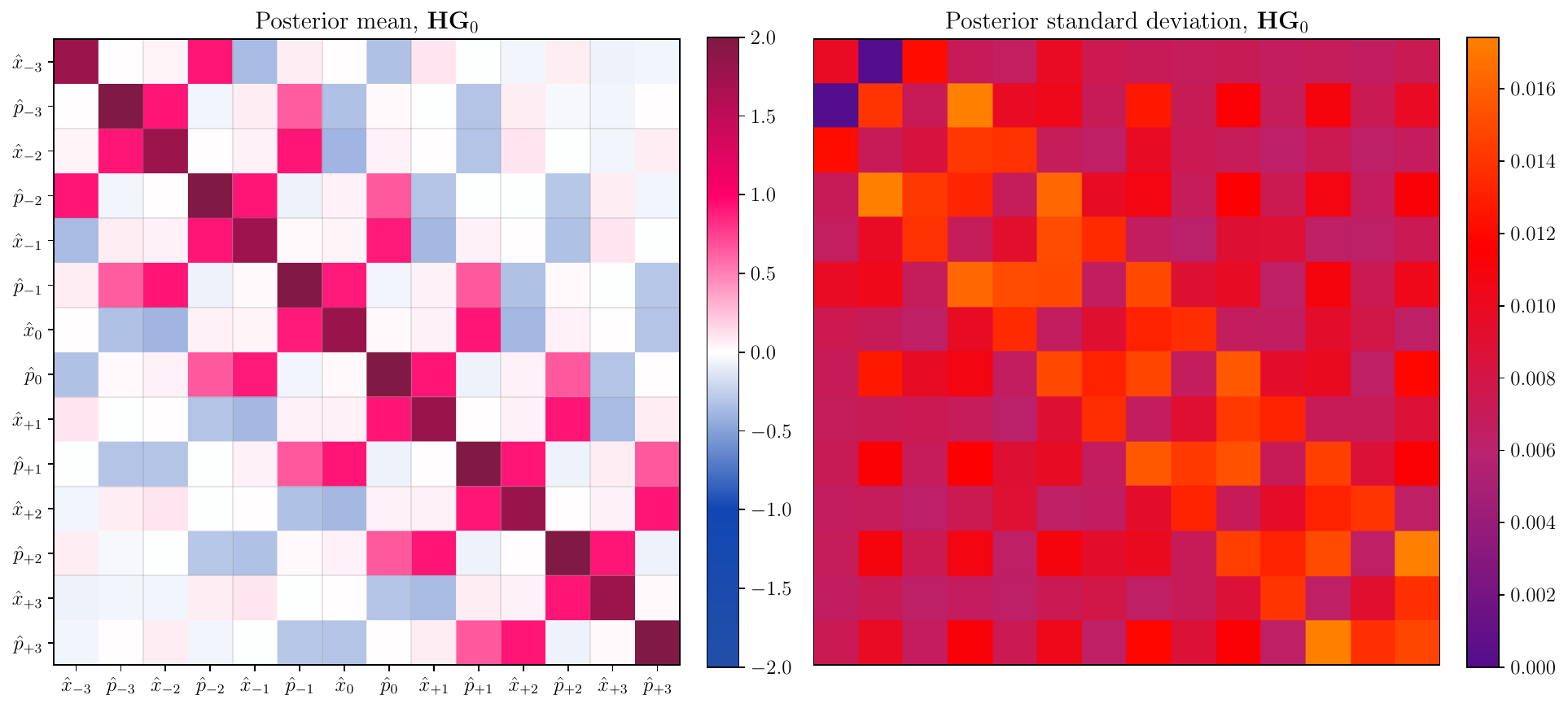}
    \caption{Posterior mean and standard deviation of the covariance matrix of the cluster state in mode $\mathbf {HG}_0$, from $200$ samples obtained by Gibbs sampling after $50$ burn-in iterations.}
    \label{fig:covariance_HG0_bayesian}
\end{figure}

The mean and standard deviation of the posterior samples obtained from the homodyne measurements of the $\mathbf{HG}_0$ mode are given in \autoref{fig:covariance_HG0_bayesian}. The Gibbs sampler is run on non-overlapping windows, which are independent up to the short-range correlations on their boundaries. All samples generated by the procedure are physical, and the acceptance rate is thus $1$.

\subsection{Experimental methods for data acquisition and tomography}

This section details the data acquisition and processing chain leading to the inputs $\xv_{j, k}$ and $\Pm_j$ of the algorithm presented in the previous section.

\subsubsection{Active phase stabilization} Active phase-locking is employed to ensure that the LO and pump have a known phase relationship, and that the loop implements a $\phi=\pi/2$ phase shift. A classical beam, the \emph{seed}, co-propagates with the pump through the waveguide. At the output, a dichroic mirror isolates the 780~nm pump beam and directs it to a photodiode, providing an error signal for parametric amplification locking. The lock point is chosen to minimize the intensity of the pump exiting the waveguide and thus maximize the power of the seed beam continuing its path through the loop and to the detector. Such a \emph{bottom-of-the-fringe} lock is achieved by applying a $25$~kHz modulation frequency to the seed. A Red Pitaya FPGA board running the PyRPL \cite{Neuhaus2024PyRPL} firmware produces a control signal sent to a piezo-actuated mirror in the seed's path. A 99:1 leak at one of the mirrors inside the loop and a photodiode allow us to monitor the intensity $I(\phi)$ of the classical beam circulating in the loop.

The $\phi = \pi/2$ point is identified on an electronic spectrum analyzer with the squeezing criterion of \autoref{sec:spectrum}: the amount of squeezing at frequency $\tau / 4 = 25$~MHz is minimal. The intensity measured at this point serves as the setpoint of a proportional-integral (PI) controller acting on a piezo mounted on one of the mirrors in the loop. Finally, a third piezo-actuated mirror is swept continuously at a frequency of $0.8$~Hz, without locking, to scan the phase $\theta$ between the quantum signal and the LO. This phase can be estimated from the interference signal measured at the DC output of the homodyne detector. An optical chopper with a frequency of 500~Hz periodically blocks the seed beam. When the seed is blocked, PI controllers hold their input error signals and output control signals, and measurements are taken. Given the slow scanning frequency, $\theta$ can be assumed constant over an acquisition window of $1$~ms.

\subsubsection{Data acquisition}

The signal from the homodyne detector, the electronic design of which is presented in \cite{Kouadou2026Homodyne}, is amplified by a wideband low-noise amplifier (Mini-Circuits ZFL-1000LN+) and filtered by an analog 100~MHz notch filter which eliminates the residual component at the repetition rate of the laser caused by imperfect balancing of the two detection arms, thus preserving vertical resolution for the weaker signal before analog-to-digital conversion. An oscilloscope (LeCroy WaveRunner 8108HD) records, at equal intervals, over a duration of $1.6$~s, twenty $500$~µs long blocks centered at a transition of the chopper wheel sync signal. Within the first $100$~µs of a block, during which the seed beam is still visible, the DC output of the homodyne detector provides an interference signal proportional to $\cos \theta$. Within the last $150$~µs of a block, during which the seed beam is blocked, a sequence of $K=15000$ quadrature measurements is extracted by the following digital signal processing chain.

A fourth-order Butterworth high-pass filter with a cutoff frequency of $1$~MHz, a cascade of second-order notch filters with a Q-factor of 100 at multiples of the laser repetition rate, and a fourth-order Butterworth low-pass filter at $400$~MHz eliminate signal components outside the band of interest. The result is then passed through a matched filter, whose impulse response is the time-reversed copy of the detector's response. Quadrature measurements are sampled at the laser repetition rate and at a time offset chosen to maximize their variance \cite{oerder1988digital}. Finally, a 10-tap whitening filter, calibrated on a sequence of shot noise, is applied to the sequence of quadrature measurements to cancel remaining weak correlations between adjacent pulses introduced by the tails of all filters involved in this chain.

\subsubsection{Tomography datasets}

In the single-mode tomography case, the LO is fixed to one of the Hermite-Gauss modes (center wavelength of $1559$~nm, width of $12$~nm), and the acquired data consists of five batches of $K$ quadrature samples for 20 distinct measurement angles, for a total of $M=100$ measured modes and $KM = 1.5$~million samples. To reconstruct the covariance matrix $\Vm$ on a temporal horizon of $W=7$ adjacent pulses, sliding windows of quadrature samples are used as input to the maximum-likelihood tomography algorithm. The vectors $\xv_{j,k} = \left(x_{j, k - \frac{W - 1}{2}}, \dots, x_{j, k + \frac{W - 1}{2}}\right)^T$ are thus considered, containing consecutive measurements of the $\xh \cos \theta_j + \ph \sin \theta_j$ operator. $\theta_j$ is the homodyne phase for the $j$-th measurement sequence, and $\mathbf{P}_j = \mathbf{I}_W \otimes \begin{pmatrix} \cos\theta_j & \sin\theta_j \end{pmatrix}$ is the $W \times 2W$ matrix expressing the covariance $\Vm_j$ of the measured quadrature operators from the full covariance matrix $\Vm$. Note that the overlapping windows are not independent, but each samples the same state of $W$ adjacent pulses, so treating them as independent does not bias the estimate of $\Vm$ and uses every measurement (i.e., we maximize a composite marginal likelihood).

To characterize the state in a time-frequency basis, indexed by one of $N=6$ frexels and one of $W=5$ adjacent time-bins, the acquisition procedure previously described is repeated for an overcomplete set of $56$ LO modes formed by activating up to 4 frexels among 6. The 6 frexels are $3$~nm wide, extend on either side of $1559$~nm, and carry equal LO power. Two acquisitions, 20 homodyne angles each, are taken for each pattern, resulting in $M = 2240$ distinct measurement configurations. The matrix $\mathbf{P}_j$, of size $W \times 2WN$, takes the form:

\begin{equation}
\Pm_j = \Id_W \otimes \uv_j^{T} \otimes \begin{pmatrix}\cos\theta_j & \sin\theta_j\end{pmatrix},
\end{equation}

with the vectors $\uv_j$ of dimension $N$ describing the LO mode used for the $j$-th measurement sequence.

In the single-mode case, from a covariance matrix, the weighted single-rail cluster state nullifier variance $\Var \nullh$ can be estimated from the central block $\Vt_c$ of $\Vt$ as:
\def\tg{\bm\tilde\Gamma}
\begin{equation}
\widetilde{\Var \nullh} = \mathbf u_\delta \Vt_c \mathbf u_\delta^T,\text{ with } \mathbf u_\delta = \frac{1}{\mathcal{N}} \begin{pmatrix}  -1 & 0 & 0 & \frac{1}{\sqrt 2} & -1 & 0 \end{pmatrix}.
\end{equation}

\subsubsection{Parameters fitted from experimental data}
\label{sec:fit}
The reconstructed covariance matrix in each of the six Hermite-Gauss supermodes can be fitted to a model of the loop by least squares, the free parameters being the covariance matrix $\Vin$ of the input state, the loop phase $\phi$, and efficiency $\eta$. Eigenanalysis of $\Vin$ provides the input squeezing and anti-squeezing values. All parameters are given in \autoref{tbl:fit_sqz}.

\begin{table}
\begin{tabular}{llrrrr}
\toprule
Mode & Nullifier (dB) & $\eta$ & $\phi$ (°) & Squeezing (dB) & Anti-squeezing (dB) \\
\midrule
$\mathbf{HG}_0$ & $-1.30$ & 0.88 & 89.2 & $-1.72$ & 6.75 \\
$\mathbf{HG}_1$ & $-1.26$ & 0.89 & 88.3 & $-1.64$ & 6.86 \\
$\mathbf{HG}_2$ & $-1.18$ & 0.89 & 89.2 & $-1.48$ & 6.67 \\
$\mathbf{HG}_3$ & $-1.05$ & 0.88 & 90.0 & $-1.42$ & 6.64 \\
$\mathbf{HG}_4$ & $-0.72$ & 0.84 & 90.2 & $-1.28$ & 6.76 \\
$\mathbf{HG}_5$ & $-0.70$ & 0.90 & 90.5 & $-0.87$ & 6.24 \\
\bottomrule
\end{tabular}
\caption{Fitted nullifier variance, loop parameters, and input state squeezing and anti-squeezing levels from the reconstructed covariance matrices of the first $\mathbf{HG}$ supermodes.}
\label{tbl:fit_sqz}
\end{table}

\begin{figure}
    \centering
    \includegraphics[width=0.5\textwidth]{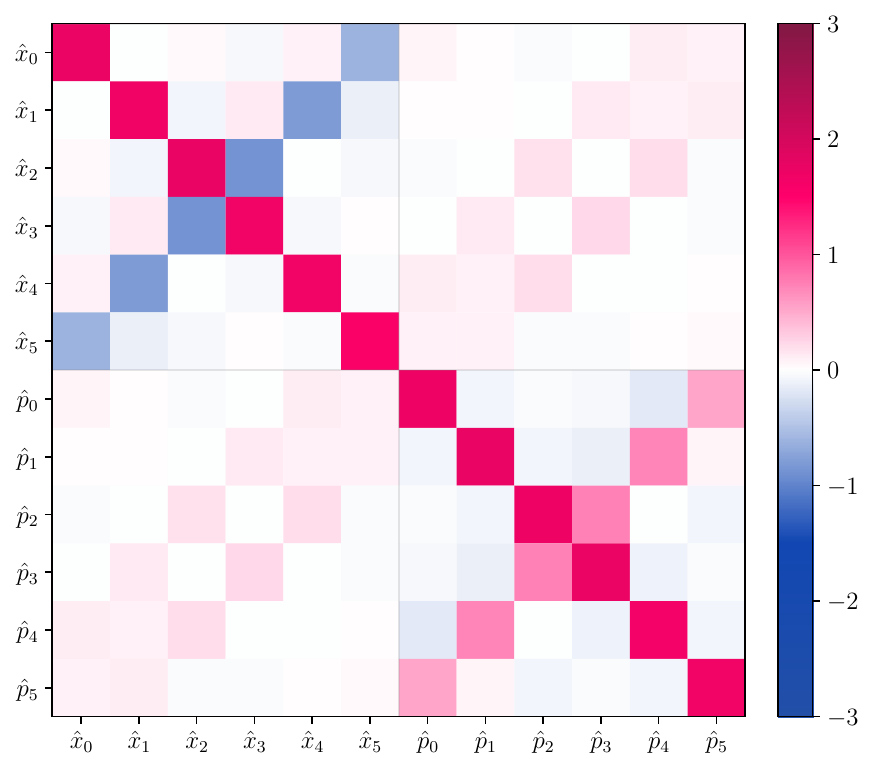}
    \caption{Fitted covariance matrix of the state $\Vin$ entering the loop, in a $6$-frexel basis.}
    \label{fig:fitted_vin}
\end{figure}

For the time-frequency covariance matrix, which was acquired under different alignment conditions, a least-squares fit of the loop parameters and multi-spectral input state gives $\phi=81.5^\circ$ and $\eta=0.90$. $\Vin$, plotted in \autoref{fig:fitted_vin}, exhibits the characteristic SPDC structure: frexels are correlated in pairs placed symmetrically about half the central frequency of the pump. Eigenvalue analysis of $\Vin$ reveals an input squeezing level of $1.4$~dB and $4.4$~dB of anti-squeezing. 

\subsubsection{Entanglement witnesses}

The entanglement of the single-rail cluster states is assessed with the positive-partial-transpose (PPT) criterion \cite{Simon2000PPT}, applied to the covariance matrix $\Vm$ reconstructed over $W=7$ adjacent pulses in each Hermite-Gauss supermode. For a bipartition of the pulses into two groups, partial transposition amounts to flipping the sign of the $\ph$ quadratures of one group. If the resulting matrix violates the physicality constraint \eqref{eqn:physicality_contraint}, i.e. if its smallest symplectic eigenvalue $\nu_{\mathrm{PT}}$ is below 1, the two groups are entangled. \autoref{tbl:cluster_ppt} reports $\nu_{\mathrm{PT}}$ for two representative bipartitions: the central pulse against the six others, and odd against even pulses, which separates every pair of adjacent pulses. The table also gives the number of entangled bipartitions among the $2^{W-1}-1=63$ possible ones. 
The three bipartitions that do not violate the criterion are those that isolate the first pulse, the last pulse, or both. This is a boundary effect arising from the finite temporal extent of the covariance matrices, which do not capture correlations beyond the seven-pulse window. Both representative bipartitions show entanglement in all supermodes except $\mathbf{HG}_4$. For this mode, $\nu_{\mathrm{PT}}$ is above 1 for the odd-even bipartition; a higher homodyne detection efficiency could bring it below this threshold.

\begin{table}
\begin{tabular}{lllr}
\toprule
Mode & $\nu_{\mathrm{PT}}$, central pulse vs. others & $\nu_{\mathrm{PT}}$, odd vs. even & Entangled bipartitions (/63) \\
\midrule
$\mathbf{HG}_0$ & 0.86 [0.84, 0.86] & 0.87 [0.86, 0.88] & 60 [60, 60] \\
$\mathbf{HG}_1$ & 0.86 [0.85, 0.87] & 0.88 [0.86, 0.88] & 60 [58, 60] \\
$\mathbf{HG}_2$ & 0.87 [0.86, 0.87] & 0.88 [0.87, 0.88] & 58 [57, 60] \\
$\mathbf{HG}_3$ & 0.90 [0.88, 0.90] & 0.91 [0.90, 0.92] & 46 [46, 52] \\
$\mathbf{HG}_4$ & 0.98 [0.98, 0.99] & 1.02 [1.00, 1.02] & 16 [10, 26] \\
$\mathbf{HG}_5$ & 0.96 [0.95, 0.97] & 0.98 [0.97, 0.98] & 32 [32, 33] \\
\bottomrule
\end{tabular}
\caption{PPT entanglement criterion applied to the reconstructed covariance matrices of the first $\mathbf{HG}$ supermodes. $\nu_{\mathrm{PT}}$ is the smallest symplectic eigenvalue of the partially transposed matrix; a bipartition is entangled when $\nu_{\mathrm{PT}} < 1$. The last column gives the number of entangled bipartitions among the 63 possible ones. Brackets give the 95\% credible intervals obtained from the posterior samples of \autoref{sec:bayesian}.}
\label{tbl:cluster_ppt}
\end{table}

\subsection{Derivation of the teleportation protocol}
\label{sec:teleportation_derivation}

This section details the teleportation protocol outlined in the main text. We start again with the nullifiers of the frequency modes $\mathbf{s}_{\pm}=(\mathbf{f}_1\pm\mathbf{f}_2)/\sqrt{2}$:
$$
\left\{
\begin{aligned}
\hat{p}_{k,\mathbf{s}_{+}}
&=
\hat{x}_{k-1,\mathbf{s}_{+}}
+
\hat{x}_{k+1,\mathbf{s}_{+}},\\
-\hat{x}_{k,\mathbf{s}_{-}}
&=
\hat{p}_{k-1,\mathbf{s}_{-}}
+
\hat{p}_{k+1,\mathbf{s}_{-}}.
\end{aligned}
\right.
$$

The protocol consists of two steps. First, selected graph nodes are measured to isolate the relevant modes and shape their correlations. Second, the remaining nullifiers are expressed in the $\{\mathbf{f}_1,\mathbf{f}_2\}$ basis and additional measurements are performed to extract perfect correlations between $\mathbf{f}_1$ at time $k=0$ and $\mathbf{f}_2$ at time $k=1$.

\paragraph{Step 1.} We measure $\hat{p}$ in both modes $\mathbf{s}_{+}$ and $\mathbf{s}_{-}$ at time bins $k=-1$ and $k=2$. We also measure $\hat{x}$ in mode $\mathbf{s}_{+}$ at $k=-2$ and $k=3$. On the $\mathbf{s}_{+}$ rail, these measurements leave two independent $\hat{x}$-squeezed states in modes $(0,\mathbf{s}_{+})$ and $(1,\mathbf{s}_{+})$. On the $\mathbf{s}_{-}$ rail, they leave a two-node cluster state connecting $(0,\mathbf{s}_{-})$ and $(1,\mathbf{s}_{-})$.\\
After applying displacements conditioned on the measurement outcomes, the four remaining modes satisfy:
$$
\left\{
\begin{aligned}
\hat{x}_{0,\mathbf{s}_{+}} &= 0,\\
\hat{x}_{1,\mathbf{s}_{+}} &= 0,\\
\hat{p}_{0,\mathbf{s}_{-}} &= -\hat{x}_{1,\mathbf{s}_{-}},\\
\hat{p}_{1,\mathbf{s}_{-}} &= -\hat{x}_{0,\mathbf{s}_{-}}.
\end{aligned}
\right.
$$

\paragraph{Step 2.} Expressed in the $\{\mathbf{f}_1,\mathbf{f}_2\}$ basis, these relations become:
$$
\left\{
\begin{aligned}
\hat{x}_{0,\mathbf{f}_1}
&= -\hat{x}_{0,\mathbf{f}_2},\\
\hat{x}_{1,\mathbf{f}_1}
&= -\hat{x}_{1,\mathbf{f}_2},\\
\hat{p}_{0,\mathbf{f}_1}-\hat{p}_{0,\mathbf{f}_2}
&= \hat{x}_{1,\mathbf{f}_2}-\hat{x}_{1,\mathbf{f}_1},\\
\hat{p}_{1,\mathbf{f}_1}-\hat{p}_{1,\mathbf{f}_2}
&= \hat{x}_{0,\mathbf{f}_2}-\hat{x}_{0,\mathbf{f}_1}.
\end{aligned}
\right.
$$
Measuring $\hat{p}_{0,\mathbf{f}_2}$ and $\hat{p}_{1,\mathbf{f}_1}$ and applying the corresponding displacement corrections leads to the relations announced in the main text:
$$
\left\{
\begin{aligned}
\hat{p}_{0,\mathbf{f}_1}
&= 2\hat{x}_{1,\mathbf{f}_2},\\
\hat{x}_{0,\mathbf{f}_1}
&= \frac{1}{2}\hat{p}_{1,\mathbf{f}_2}.
\end{aligned}
\right.
$$

For the 50:50 beam-splitter of our experiment, the nullifiers are weighted, and the same protocol gives $\hat{p}_{0,\mathbf{f}_1}=\sqrt{2}\,\hat{x}_{1,\mathbf{f}_2}$ and $\hat{x}_{0,\mathbf{f}_1}=\hat{p}_{1,\mathbf{f}_2}/\sqrt{2}$, so that the teleported state is squeezed by $3$~dB instead of $6$~dB.

\subsection{Simulation of reservoir dynamics}
\label{sec:reservoir}

The state of the whole system (loop, entry and exit of the loop) is Gaussian and entirely described by its covariance matrix. With $\Vm^{\mathrm{loop}}_k$ the covariance of the state circulating in the loop, and $\Vin$ the input state,
\begin{equation}
\begin{pmatrix} \Vm^{\mathrm{loop}}_k & \Vm_{c,k} \\ \Vm_{c,k}^T & \Vm^{\mathrm{out}}_k \end{pmatrix}
= \mathcal{S}(\Um_{\mathrm{BS}}) \left[ \Vin \oplus \mathcal S(\Um_k) \left( \eta \Vm^{\mathrm{loop}}_{k-1}
+ (1 - \eta) \Id \right) \mathcal{S}(\Um_k)^T \right] \mathcal{S}(\Um_{\mathrm{BS}})^T .
\label{eqn:loop_recursion}
\end{equation}

$\Um_{\mathrm{BS}}$ is the 50:50 beam-splitter unitary and \begin{equation}
    \Um_k = \operatorname{diag}(e^{i \phi_{k,1}}, \dots, e^{i \phi_{k,N}}), \qquad \phi_{k,m} = \phi + \pi \alpha_m s_{k,m},
\end{equation}

the unitary representing the data-dependent, frequency-selective phase modulation performed in the loop. 

The first elements of the observable $\Ob_k$ are those of $\mathbf{\Gamma}_k(0) = \Pm \Vm^{\mathrm{out}}_k \Pm^T$, with $\Pm$ the homodyne projection at angles $\bm{\theta}$.

For $l \geq 1$, $\mathbf{\Gamma}_k(l)$ can be expressed from the covariance $\mathbf{C}_k(l)$ between the circulating beam at step $k$ and $\hat{\mathbf{x}}_{k-l}$, which obeys $\mathbf{C}_k(0) = \Vm_{c,k} \Pm^T$ and $\mathbf{C}_k(l) = \sqrt{\eta} \mathbf{S}_{\mathrm{loop}} \mathcal{S}(\Um_k) \mathbf{C}_{k-1}(l-1)$, with $\mathbf{S}_{\mathrm{loop}}$ and $\mathbf{S}_{\mathrm{out}}$ blocks of the symplectic $\mathcal{S}(\Um_{\mathrm{BS}})$, that respectively map the circulating beam to itself and to the output. The expression of $\mathbf{\Gamma}_k(l)$ is then:

\begin{equation}
\mathbf{\Gamma}_k(l) = \sqrt{\eta} \Pm \mathbf{S}_{\mathrm{out}} \mathcal{S}(\Um_k) \mathbf{C}_{k-1}(l-1).
\end{equation}

In particular, its elements depend on the phase $\Phi_{k, l, m}$ accumulated by the $m$-th frexel of a pulse after $l$ round trips in the loop and appearing in the $\mathbf{C}_k(l)$ factors:

\begin{equation}
[\mathbf \Gamma_k(l)]_{m, N - m - 1} \propto t^2 \left(r \sqrt{\eta}\right)^{l}
\cos\left(\Phi_{k,l,m} + \theta_{m} + \theta_{N - m - 1}\right), \qquad \Phi_{k, l, m} = l \phi + \pi \alpha_m  \sum_{j=0}^{l-1} s_{k - j, m}.
\label{eqn:covariance_term}
\end{equation}

It should be highlighted that if instead we modulated the state before it entered the loop, or at detection, each covariance term would be a nonlinear function of at most two pairs of input vectors, allowing the implementation of an XOR function, but not of higher-order parity functions. Another possible mechanism for nonlinear memory is measurement back-action. However, back-action contributes to the reservoir dynamics only if the readout is the covariance conditioned on past measurement outcomes. Merely averaging over repetitions would yield the unconditional covariance, from which the effect of measurement back-action vanishes \cite{GarciaBeni2023ScalableReservoir,GarciaBeni2025TeleportationReservoir}. Reading out the conditional covariance would require a feedforward displacement correction on the circulating beam, a challenging task at our repetition rate.

\begin{figure}
\centering
\includegraphics[width=\textwidth]{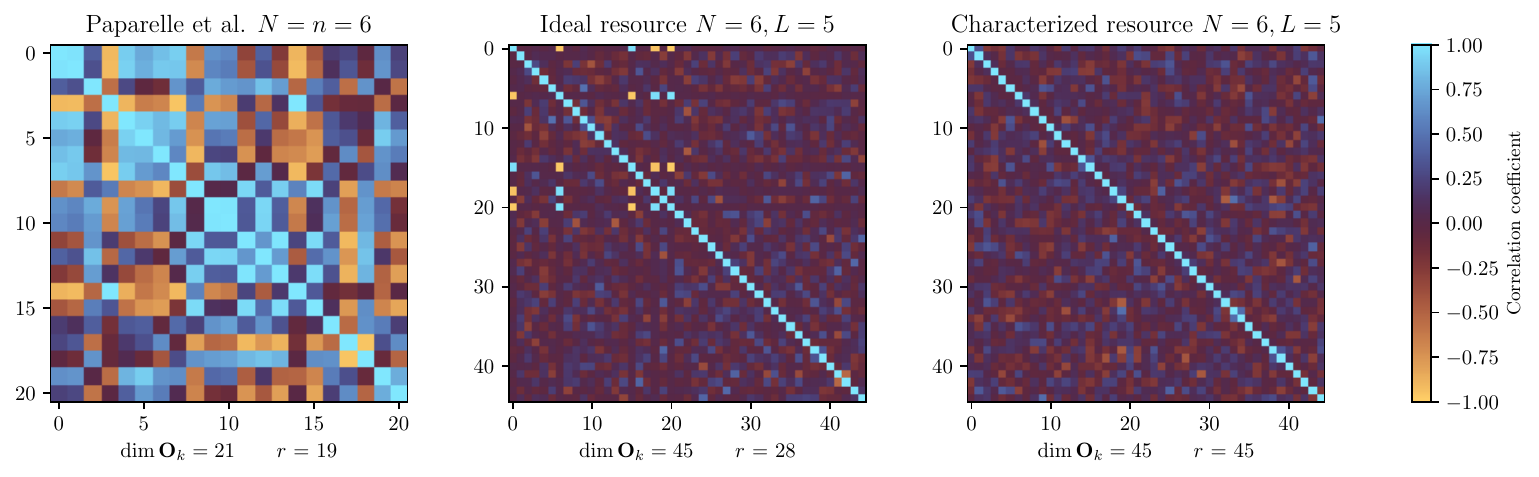}
\caption{Reservoir expressivity, measured with the correlation coefficients of all pairs of observables. For the characterized resource, the kernel quality $r$ saturates the dimension of the vector $\Ob_k$ of observables.}
\label{fig:expressivity}
\end{figure}

To assess the expressivity of the encoding scheme, we follow \cite{Paparelle2025Reservoir} and collect observables at the output of the reservoir fed with uniform random inputs, after 50 washout steps. The kernel quality metric is then defined as the rank of the matrix formed from these observations, and the redundancy between observables can be visualized with the matrix of pairwise correlation coefficients between all the observables. \autoref{fig:expressivity} shows that all reservoirs provide rich and diverse observables. For the \emph{General encoding} scheme of \cite{Paparelle2025Reservoir}, the kernel quality almost reaches the number of observables, even though some of the observables are highly (though not perfectly) correlated. For the ideal resource state, some of the observables are redundant or do not respond to changes in the input vector (rank of $28$, out of $45$ observables), while for the characterized resource, asymmetries in the covariance matrix ensure that all observables are uncorrelated.

\subsection{Chaotic attractor reconstruction with the quantum reservoirs}
\label{sec:attractor}

Beyond step-by-step time series prediction, a reservoir can also be evaluated on its ability to mimic a dynamical system. The normalized mean square error (NMSE) metric can be misleading when scoring this task: when the true state of the system is provided as input at each step (\emph{driven} evaluation \cite{Wringe2025ReservoirBenchmarking}), the predictions are continuously corrected, and even a naive model can reach a low error. A more challenging test is thus to let the reservoir run freely (\emph{closed-loop} or \emph{autonomous} evaluation), each prediction being fed back as the next input. For a chaotic system, however, even an accurate model eventually strays away from the true trajectory, so the NMSE over a long free-running sequence is not a good metric either. We thus compare the overall shape of the trajectories, by visual inspection, rather than their point-by-point agreement.

\begin{figure}
\centering
\includegraphics[width=\textwidth]{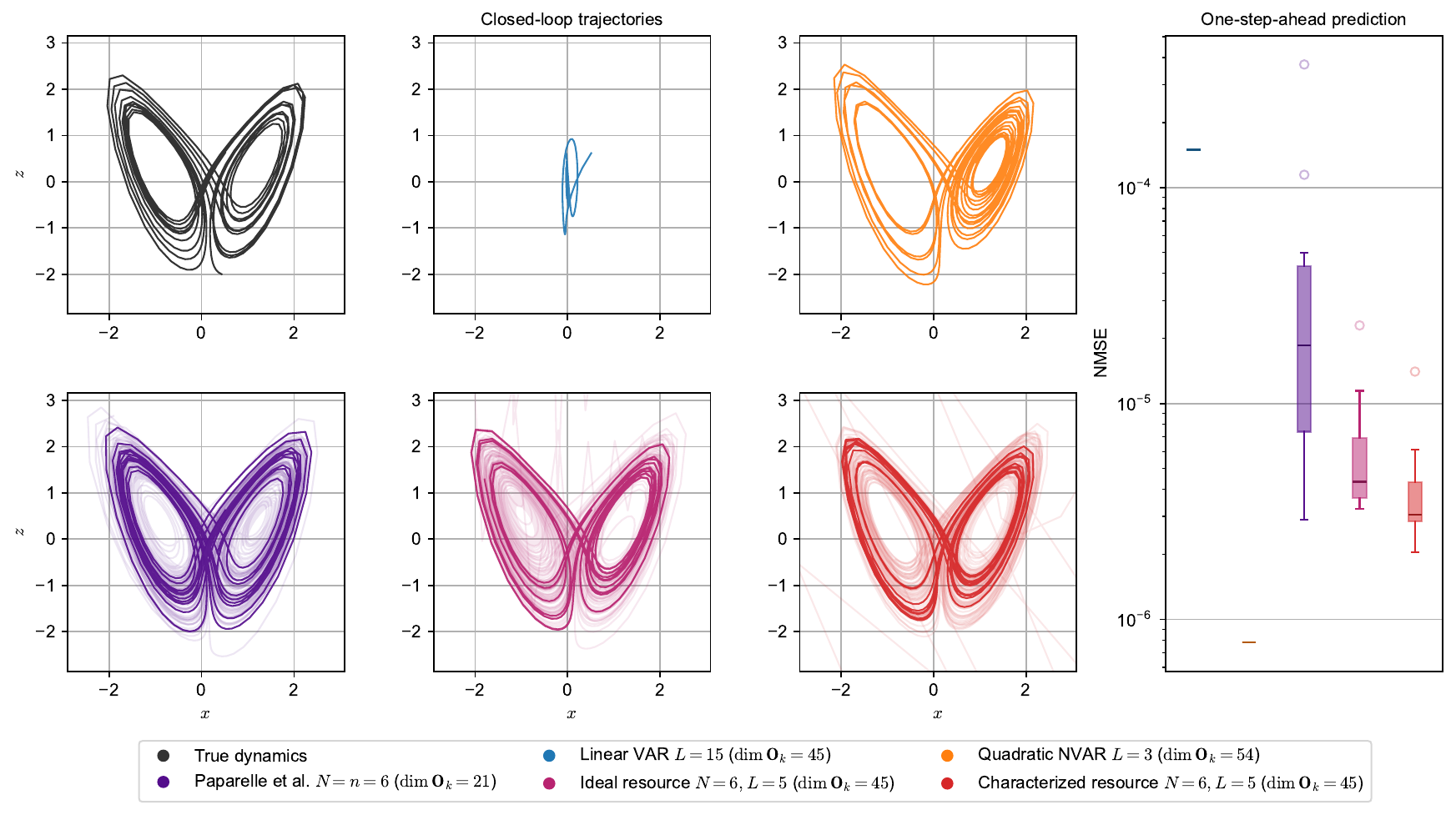}
\caption{Reconstruction of the Lorenz attractor. Left: trajectories of the true system and of the five models running in closed loop for 500 time steps. For the quantum reservoirs, one of the 10 runs is highlighted. Right: NMSE of the one-step-ahead (driven evaluation) predictions.}
\label{fig:lorenz}
\end{figure}

We compare the ability of five models to forecast the Lorenz system (sampled every $0.03$ time units): the protocol of Paparelle et al.~\cite{Paparelle2025Reservoir} ($N = n = 6$, 21 observables), our proposed modulated loop reservoir with the ideal and with the experimentally characterized resources ($N = 6$, $L = 5$, 45 observables), and two classical baselines, a linear vector autoregression (VAR) over the previous 15 time steps (45 observables) and a quadratic nonlinear VAR (NVAR, \cite{Gauthier2021NGRC}) over the previous 3 time steps (54 observables). After a washout of 50 time steps, a linear readout is trained by linear regression on 2500 time steps to predict the next state of the system, and is then evaluated on the subsequent 500 time steps. The quantum reservoirs are simulated in the limit of an infinite number of measurement shots, for 10 random draws of their parameters. \autoref{fig:lorenz} reports the trajectories obtained in closed-loop mode, and the one-step-ahead prediction NMSE.

A low one-step-ahead NMSE does not guarantee that the dynamics are captured: the linear VAR reaches an NMSE of $1.5 \times 10^{-4}$, but converges to a fixed point when running autonomously. In contrast, the protocol of Paparelle et al. and the modulated loop reservoir with the ideal and characterized resources reproduce the two-lobed shape of the attractor in respectively 9, 8 and 9 runs out of 10, with median NMSEs of $1.9 \times 10^{-5}$, $4.3 \times 10^{-6}$ and $3.0 \times 10^{-6}$. We note that even for a given model, the NMSE does not predict which runs fail: two unsuccessful runs with the ideal resource have low NMSEs ($3.5 \times 10^{-6}$ and $3.9 \times 10^{-6}$), whereas a run of the protocol of Paparelle et al. with an NMSE of $1.1 \times 10^{-4}$ reproduces the attractor shape. The quadratic NVAR, whose features are tailored to the quadratic nonlinearity of the Lorenz equations, also reproduces it, with the lowest NMSE, below $10^{-6}$.

\end{document}